\documentclass[aps,prd,10pt,twocolumn,superscriptaddress,nofootinbib,floatfix]{revtex4-2}

\usepackage[utf8]{inputenc}
\usepackage[T1]{fontenc}
\usepackage{amsmath,amssymb,amsfonts}
\usepackage{graphicx}
\usepackage{booktabs}
\usepackage{array}
\usepackage{xcolor}
\usepackage{microtype}
\usepackage{tikz}
\usetikzlibrary{decorations.pathmorphing,decorations.markings,arrows.meta,positioning}
\usepackage[bookmarks=true,colorlinks=true,linkcolor=blue,citecolor=blue,urlcolor=blue,unicode=true]{hyperref}

\makeatletter
\let\@bibdataout@init\@empty
\let\@bibdataout@rev\@empty
\let\pre@bibdata\@empty
\let\auto@bib@innerbib\@empty
\let\write@bibliographystyle\@empty
\makeatother

\newcommand{\pt}{p_{\mathrm{T}}}

\newcommand{\BR}{\mathrm{BR}}
\newcommand{\GeV}{\,\mathrm{GeV}}
\newcommand{\TeV}{\,\mathrm{TeV}}
\newcommand{\pb}{\,\mathrm{pb}}
\newcommand{\fb}{\,\mathrm{fb}}

\newcommand{\abinv}{\,\mathrm{ab}^{-1}}
\newcommand{\mSD}{m_{\mathrm{SD}}}
\newcommand{\tauDDT}{\tau_{21}^{\mathrm{DDT}}}
\newcommand{\bdtDDT}{\mathrm{BDT}_{\mathrm{DDT}}}
\newcommand{\neff}{N_{\mathrm{eff}}}

\tikzset{
  fermion/.style={draw=black, line width=0.8pt,
    postaction={decorate},
    decoration={markings, mark=at position 0.55 with {\arrow{Stealth[length=4.5pt,width=3.5pt]}}}},
  antifermion/.style={draw=black, line width=0.8pt,
    postaction={decorate},
    decoration={markings, mark=at position 0.55 with {\arrowreversed{Stealth[length=4.5pt,width=3.5pt]}}}},
  gluon/.style={draw=black, line width=0.75pt,
    decorate, decoration={coil, aspect=0.85, segment length=4.2pt, amplitude=2.8pt}},
  boson/.style={draw=black, line width=0.8pt,
    decorate, decoration={snake, segment length=5.5pt, amplitude=2.2pt}},
  scalar/.style={draw=black, line width=0.85pt, dashed},
  vtx/.style={circle, fill=black, inner sep=1.2pt}
}

\begin{document}

\title{Probing Photophobic Axion-Like Particles via Associated Photon--Jet Production and Digluon Decays at the High-Luminosity LHC}

\author{Yu-Chen Guo}
\email{ycguo@lnnu.edu.cn}
\affiliation{Center for Theoretical and Experimental High Energy Physics, Department of Physics, Liaoning Normal University, Dalian 116029, China}

\author{Li Liu}
\affiliation{Center for Theoretical and Experimental High Energy Physics, Department of Physics, Liaoning Normal University, Dalian 116029, China}

\author{Chih-Ting Lu}
\email{ctlu@njnu.edu.cn}
\affiliation{Department of Physics and Institute of Theoretical Physics, Nanjing Normal University, Nanjing 210023, China}
\affiliation{Nanjing Key Laboratory of Particle Physics and Astrophysics, Nanjing 210023, China}

\date{\today}

\begin{abstract}
Axion-like particles (ALPs) are light pseudoscalars predicted in Standard Model extensions, among which photophobic ALPs with a vanishing tree-level diphoton coupling form a key benchmark.
Even in this photophobic limit, single-photon channels remain sensitive through the gauge-invariant $aZ\gamma$ vertex and initial-state quark radiation.
We study the High-Luminosity LHC (HL-LHC) sensitivity to independent gluonic ($C_{GG}$) and electroweak ($C_{WW}$) couplings in $pp\to a\gamma j$ with $a\to gg$.
Combining boosted and resolved hadronic spectra with both production modes and their interference, we compare conventional readout ($\pt^\gamma>120\GeV$) and data scouting ($\pt^\gamma>50\GeV$) across $M_Z$.
At $15$--$50\GeV$, the HL-LHC independently probes $|C_{GG}|$ alongside tight LEP bounds on $|C_{WW}|$; near the $Z$-decay endpoint ($65$--$75\GeV$), conventional readout outperforms scouting in $|C_{WW}|$; and above $M_Z$ ($100$--$150\GeV$), scouting gives tighter $|C_{GG}|$ bounds that remain robust under background systematics.
The optimal selection depends on both ALP mass and target interaction, while competing $a\to Z\gamma$ decays above $M_Z$ saturate the digluon rate at large $|C_{WW}/C_{GG}|$ and set the boundary with direct $Z\gamma$ searches.
We further analyze photon--resonance kinematics below $M_Z$ to separate gluonic and electroweak production origins and quantify the resulting coupling-extraction bias.
These results highlight photon-tagged hadronic resonance searches as a mass-resolved probe of gluon-induced photophobic ALPs across $M_Z$, and clarify where hadron-collider scouting, lepton-collider $Z$ decays, and electroweak $Z\gamma$ searches each provide the leading sensitivity.
\end{abstract}

\maketitle

\section{Introduction}\label{sec:intro}

Quantum chromodynamics (QCD) admits a topological $\theta$ term that violates combined charge-conjugation and parity symmetry ($CP$).
Stringent experimental upper bounds on the neutron electric dipole moment indicate that strong $CP$ violation is vanishingly small~\cite{Baker:2006ts,Abel:2020pzs}.
The Peccei--Quinn mechanism resolves this strong $CP$ problem dynamically by introducing a spontaneously broken global $U(1)_{\mathrm{PQ}}$ symmetry, which predicts a light pseudo-Nambu--Goldstone boson known as the QCD axion~\cite{Peccei:1977ur,Weinberg:1977ma,Wilczek:1977cj}.
Broader extensions of the Standard Model (SM), such as string compactifications and composite Higgs models, generically predict analogous light pseudoscalars called axion-like particles (ALPs)~\cite{Bauer:2017ris,Bruggisser:2023qlp,Mimasu:2014nea}.
Unlike the QCD axion, an ALP $a$ has a mass $m_a$ that is independent of its decay constant $f_a$, allowing both parameters to be varied freely in collider phenomenology.

At energies well below the ultraviolet (UV) cutoff scale $\Lambda \sim f_a$, ALP interactions with SM fields are organized within an effective field theory (EFT)~\cite{Georgi:1986df,Brivio:2017ije,Bauer:2017ris,Bauer:2018uxu}.
The leading bosonic couplings arise at dimension five through interactions with the $SU(3)_c$, $SU(2)_L$, and $U(1)_Y$ field-strength tensors.
These dimension-five operators govern both the collider production rates and the decay branching ratios of the ALP.
An ALP that escapes the detector gives rise to missing transverse energy $E_{\mathrm{T}}^{\mathrm{miss}}$ in association with a photon or a jet $j$~\cite{Ebadi:2019newprobes,Mimasu:2014nea}.
In particular, Ebadi et al.~\cite{Ebadi:2019newprobes} studied $pp\to a\gamma j$ through the $\gamma+j+E_{\mathrm{T}}^{\mathrm{miss}}$ signature.
A prompt decay allows the ALP mass to be reconstructed.
Examples include the search for an ALP coupled only to gluons in $pp\to aj$ with $a\to gg$~\cite{Ghebretinsae:2022mhh}, and diphoton resonance searches in proton--proton and ultraperipheral heavy-ion collisions~\cite{ATLAS:2021pbpb,Bauer:2017ris}.

Because direct diphoton constraints are severe across the sub-electroweak and electroweak mass ranges, recent studies have examined the `photophobic ALP' scenario~\cite{Craig:2018ehg}.
In the photophobic scenario, the electroweak gauge couplings satisfy a cancellation after electroweak symmetry breaking so that the tree-level $a\gamma\gamma$ interaction vanishes (see Sec.~\ref{sec:theory}).
This tree-level cancellation can arise naturally from underlying UV symmetries, including left--right symmetric completions~\cite{Craig:2018ehg}.
Crucially, suppressing the tree-level diphoton coupling does not make all photon-bearing final states insensitive.
Electroweak gauge invariance leaves the mixed $aZ\gamma$ vertex active alongside $aZZ$ and $aW^+W^-$, while radiative loops generate only a suppressed, mass-dependent diphoton coupling~\cite{Craig:2018ehg,Aiko:2023trb,Aiko:2024asg}.

Studies of photophobic ALPs at the LHC and the High-Luminosity LHC (HL-LHC)~\cite{Dainese:2019hl} have explored decays into $Z\gamma$~\cite{Ding:2024lum} and $W^+W^-$~\cite{Mao:2024cpc,Feng:2026wwjj}, as well as constraints from Run-2 multiboson searches~\cite{Aiko:2024asg}.
Multiboson and dijet measurements also probe virtual ALP exchange~\cite{Bonilla:2022pxu,Esser:2025globalfit}.
In particular, the global fit of Esser et al.~\cite{Esser:2025globalfit} constrains gluon and electroweak couplings simultaneously for $m_a^2\ll\hat{s}$, where $\sqrt{\hat{s}}$ is the partonic center-of-mass energy.
For long-lived photophobic ALPs, displaced decays have been studied in association with two jets at the HL-LHC~\cite{Yue:HLjets}.
Broader collider searches for ALPs have also been explored at future $e^+e^-$~\cite{Zhang:2021sio,Wang:2022ock,Bao:2025tqs}, high-energy muon~\cite{Han:2022mzp}, $ep$~\cite{Yue:2019gbh}, and Electron--Ion~\cite{Leys:2026daz} colliders.
An independent coupling to gluons changes both the ALP lifetime and the available production channels.

We study the hadronic signal $pp\to a\gamma j$ with $a\to gg$. 
The photophobic condition requires the tree-level $a\gamma\gamma$ coupling to vanish, but imposes no additional constraint on the gluonic coupling $C_{GG}$. We therefore treat $C_{GG}$ and $C_{WW}$ as two independent parameters throughout this study. 
Both couplings arise when heavy states carry color and electroweak charges~\cite{Esser:2025globalfit,Aiko:2024asg}.
Demanding an associated photon is directly motivated by this structure.
Even though diphoton production and decay are suppressed, a single photon can be emitted either directly from the unsuppressed $aZ\gamma$ vertex or from initial-state quark radiation in gluon-induced production.
Both mechanisms populate a resonance at the same hadronic mass, and probing two ALP operators in a single channel raises the question of how rate reach and kinematic origin interact~\cite{Cheung:interference}.

ATLAS and CMS have used a hard photon to trigger on low-mass hadronic resonances recoiling against initial-state radiation~\cite{ATLAS:2025pgam,CMS:EXO24027,CMS:EXO24007}.
For an ALP lighter than the $Z$ boson of mass $M_Z=91.1876\GeV$, the decay $Z\to a\gamma$ imposes a second mass constraint because combining the photon with the hadronic resonance reconstructs the parent $Z$.
The same decay was probed at the Large Electron--Positron Collider (LEP) by L3, OPAL, and ALEPH~\cite{Craig:2018ehg,Adriani:1992L3,L3:1996dmt,OPAL:1996,ALEPH:1998}.
Below $M_Z$, the digluon branching fraction is close to unity over our coupling range.
Radiative $Z$ decays at LEP therefore constrain $C_{WW}$ almost independently of $C_{GG}$, whereas direct $pp\to a\gamma j$ production at the HL-LHC remains sensitive to $C_{GG}$ even when $C_{WW}=0$.
Above $M_Z$, the same $aZ\gamma$ vertex opens $a\to Z\gamma$, which competes with $a\to gg$ and limits the digluon signal rate at large $|C_{WW}/C_{GG}|$.

We analyze nine ALP masses from $15$ to $150\GeV$, below the $a\to W^+W^-$ threshold, at $\sqrt{s}=14\TeV$, integrated luminosity $\mathcal{L}=3\abinv$, and $f_a=10\TeV$.
We account for both production mechanisms and their interference across the $(C_{GG}, C_{WW})$ plane, combining boosted and resolved hadronic mass spectra.
We compare conventional readout (Benchmark~A, $\pt^\gamma>120\GeV$) and data scouting (Benchmark~B, $\pt^\gamma>50\GeV$) to map out which experimental selection strategy best matches each mass region and coupling direction, rather than assuming that a lower photon threshold is universally advantageous.

Section~\ref{sec:theory} relates the couplings to the decay widths.
Section~\ref{sec:sim} describes the signal and background simulations, mass-independent dijet pairing, and event selection.
Section~\ref{sec:results} presents the statistical framework, fiducial $\mathrm{CL}_s$ limits, and ALP coupling constraints across $M_Z$.
Section~\ref{sec:discussion} examines the interplay between gluonic and electroweak couplings, discussing LEP complementarity and search strategies across $M_Z$.
Section~\ref{sec:conclusions} connects these results back to the physics of photophobic ALPs and summarizes our conclusions and outlook.
Appendix~\ref{app:checks} examines decay widths, post-selection EFT energy scales, background shape systematics, and finite-simulation template stability.

\section{Theoretical framework}\label{sec:theory}

We describe the interactions of a pseudoscalar ALP field $a$ with the SM gauge bosons using the gauge-invariant dimension-five effective Lagrangian~\cite{Georgi:1986df,Brivio:2017ije,Bauer:2017ris},
\begin{align}
  \mathcal{L}_{\mathrm{int}} = -\frac{a}{f_a}\Big(
    &C_{GG}\, G_{\mu\nu}^{A}\widetilde{G}^{A\mu\nu}
    + C_{WW}\, W_{\mu\nu}^{I}\widetilde{W}^{I\mu\nu} \nonumber\\
    &+ C_{BB}\, B_{\mu\nu}\widetilde{B}^{\mu\nu}
  \Big).
  \label{eq:lag}
\end{align}
Here $C_{GG}$, $C_{WW}$, and $C_{BB}$ are dimensionless Wilson coefficients for the $SU(3)_c$, $SU(2)_L$, and $U(1)_Y$ gauge groups, respectively.
The adjoint indices $A$ and $I$ label color and weak isospin.
For each field-strength tensor $X_{\mu\nu} \in \{G_{\mu\nu}^A, W_{\mu\nu}^I, B_{\mu\nu}\}$, the dual tensor is defined as $\widetilde{X}^{\mu\nu} = (1/2)\epsilon^{\mu\nu\rho\sigma} X_{\rho\sigma}$, where $\epsilon^{\mu\nu\rho\sigma}$ is the Levi-Civita tensor.
Throughout this work we set the derivative ALP--Higgs/fermion coupling $C_{a\Phi} = 0$, restricting attention to the pure gauge-boson sector of Eq.~\eqref{eq:lag}.

After electroweak symmetry breaking, the neutral gauge eigenstates rotate into the physical photon $A_\mu$ and $Z$-boson $Z_\mu$ fields via $B_\mu = c_W A_\mu - s_W Z_\mu$ and $W_\mu^3 = s_W A_\mu + c_W Z_\mu$.
Here $s_W \equiv \sin\theta_W$ and $c_W \equiv \cos\theta_W$ denote the sine and cosine of the weak mixing angle $\theta_W$.
The photon, $Z$, and $W^\pm$ field strengths are $F_{\mu\nu}$, $Z_{\mu\nu}$, and $W^\pm_{\mu\nu}$, respectively.
Denoting the effective coupling of $a$ to a pair of gauge bosons $V,V'$ by $g_{aVV'}$, we write the mass-basis interactions as
\begin{align}
  \mathcal{L}_{\mathrm{int}} \supset
  &-\frac{1}{4} g_{a\gamma\gamma}\, a F_{\mu\nu}\widetilde{F}^{\mu\nu}
   -\frac{1}{2} g_{aZ\gamma}\, a F_{\mu\nu}\widetilde{Z}^{\mu\nu} \nonumber\\
  &-\frac{1}{4} g_{aZZ}\, a Z_{\mu\nu}\widetilde{Z}^{\mu\nu}
   -\frac{1}{2} g_{aWW}\, a W_{\mu\nu}^{+}\widetilde{W}^{-\mu\nu} \nonumber\\
  &-\frac{1}{4} g_{agg}\, a G_{\mu\nu}^{A}\widetilde{G}^{A\mu\nu}.
  \label{eq:mass_basis}
\end{align}
The tree-level matching relations are
\begin{align}
  g_{a\gamma\gamma}^{\mathrm{tree}} &= \frac{4}{f_a}\left(C_{BB} c_W^2 + C_{WW} s_W^2\right), \label{eq:g_agg_ew} \\
  g_{aZ\gamma}^{\mathrm{tree}} &= \frac{4 s_W c_W}{f_a}\left(C_{WW} - C_{BB}\right), \label{eq:g_aZg} \\
  g_{aZZ}^{\mathrm{tree}} &= \frac{4}{f_a}\left(C_{WW} c_W^2 + C_{BB} s_W^2\right), \\
  g_{aWW}^{\mathrm{tree}} &= \frac{4}{f_a} C_{WW}, \qquad
  g_{agg}^{\mathrm{tree}} = \frac{4}{f_a} C_{GG}.
\label{eq:g_agg_qcd}
\end{align}

The photophobic condition~\cite{Craig:2018ehg,Ding:2024lum}, $g_{a\gamma\gamma}^{\mathrm{tree}}=0$, fixes the ratio in Eq.~\eqref{eq:g_agg_ew},
\begin{equation}
  C_{BB} = -\tan^2\theta_W\, C_{WW}.
  \label{eq:photophobic}
\end{equation}
Substituting Eq.~\eqref{eq:photophobic} into Eq.~\eqref{eq:g_aZg} simplifies the $aZ\gamma$ coupling to
\begin{equation}
  g_{aZ\gamma}^{\mathrm{tree}} = \frac{4\tan\theta_W}{f_a}\, C_{WW},
  \label{eq:g_aZg_pp}
\end{equation}
while imposing no restriction on $C_{GG}$, which remains an independent free parameter.
For fixed $m_a$ and $f_a$, the independent coupling parameters are $|C_{GG}|$, $|C_{WW}|$, and their relative sign $\epsilon\equiv\mathrm{sgn}(C_{GG}C_{WW})$, since an overall sign flip of both couplings leaves all physical rates invariant.
The cancellation in Eq.~\eqref{eq:photophobic} removes tree-level diphoton decays while preserving single-photon emission through the mixed vertex in Eq.~\eqref{eq:g_aZg_pp}.

For $m_a<M_Z$, this mixed vertex yields the partial width~\cite{Craig:2018ehg}
\begin{equation}
  \Gamma(Z\to a\gamma)=\frac{g_{aZ\gamma}^2 M_Z^3}{96\pi}
    \left(1-\frac{m_a^2}{M_Z^2}\right)^3.
  \label{eq:rare_Z}
\end{equation}
At fixed mass, the rate for $Z\to a\gamma\to\gamma gg$ is proportional to $C_{WW}^2\,\BR(a\to gg)$ in the narrow-width approximation, so $C_{GG}$ enters this rare decay only through the branching fraction.
For $m_a>M_Z$, the same vertex allows the ALP to decay into an on-shell $Z$ boson and a photon.

Over our mass range $m_a \in [15, 150]\GeV$ ($m_a < 2M_W$), the tree-level two-body $W^+W^-$ and $ZZ$ decays remain kinematically closed.
With $\Theta$ denoting the Heaviside step function, the leading two-body partial widths are
\begin{align}
  \Gamma(a \to gg) &= \frac{g_{agg}^2\, m_a^3}{8\pi} = \frac{2 C_{GG}^2\, m_a^3}{\pi f_a^2}, \label{eq:gam_gg} \\
  \Gamma(a \to Z\gamma) &= \frac{\tan^2\theta_W\, C_{WW}^2\, m_a^3}{2\pi f_a^2} \nonumber\\
    &\quad \times \left(1 - \frac{M_Z^2}{m_a^2}\right)^3 \Theta(m_a - M_Z).
\label{eq:gam_Zg}
\end{align}
When $|C_{GG}|$ is very small and $m_a < M_Z$, $a\to gg$ is the only open tree-level two-body decay, yet one-loop $W$-boson radiation still induces $a\to\gamma\gamma$ and can lower $\BR(a\to gg)$.
To check this effect, we also evaluate the exact one-loop $W$-boson-induced diphoton coupling~\cite{Craig:2018ehg},
\begin{equation}
  g_{a\gamma\gamma}^{1\text{-loop},W} = \frac{8\alpha_{\mathrm{em}}}{\pi}\frac{C_{WW}}{f_a}\, B_2\!\left(\frac{4M_W^2}{m_a^2}\right),
  \label{eq:g_agg_wloop}
\end{equation}
where $\alpha_{\mathrm{em}}=1/127.9$ is the fine-structure constant and $M_W = M_Z\sqrt{1-s_W^2} = 79.824\GeV$.
The loop function is $B_2(\tau) = 1 - (\tau - 1)f(\tau)^2$ with $f(\tau) = \arcsin(1/\sqrt{\tau})$ for $\tau \ge 1$ ($m_a < 2M_W$).
This radiative interaction contributes to the total width $\Gamma_{\mathrm{tot}} = \Gamma(a\to gg) + \Gamma(a\to Z\gamma) + \Gamma(a\to\gamma\gamma)^{1\text{-loop},W}$ via
\begin{align}
  \Gamma(a\to\gamma\gamma)^{1\text{-loop},W}
  &= \frac{(g_{a\gamma\gamma}^{1\text{-loop},W})^2\, m_a^3}{64\pi} \nonumber\\
  &= \frac{\alpha_{\mathrm{em}}^2 C_{WW}^2\, m_a^3}{\pi^3 f_a^2}\,
     \left|B_2\!\left(\frac{4M_W^2}{m_a^2}\right)\right|^2,
  \label{eq:gam_gamgam_wloop}
\end{align}
giving the digluon branching ratio
\begin{equation}
  \BR(a\to gg) = \frac{\Gamma(a\to gg)}{\Gamma_{\mathrm{tot}}} = \frac{C_{GG}^2}{C_{GG}^2 + \kappa(m_a) C_{WW}^2},
  \label{eq:br_agg}
\end{equation}
where
\begin{align}
  \kappa(m_a) &= \frac{\tan^2\theta_W}{4}\left(1-\frac{M_Z^2}{m_a^2}\right)^3 \Theta(m_a-M_Z) \nonumber\\
  &\quad + \frac{\alpha_{\mathrm{em}}^2}{2\pi^2}\left|B_2\!\left(\frac{4M_W^2}{m_a^2}\right)\right|^2.
  \label{eq:kappa_def}
\end{align}
At masses well below $2M_W$, the loop function satisfies $B_2(4M_W^2/m_a^2)\simeq m_a^2/(6M_W^2)$.
The loop-induced diphoton decay reduces $\BR(a\to gg)$ by less than $0.05\%$ at the nine masses studied, with the largest effect at $100\GeV$ for $|C_{GG}|=0.05$ and $|C_{WW}|=3$.
We neglect off-shell three-body decays in our baseline branching-fraction model.
At $|C_{GG}|=0.05$ and $|C_{WW}|=3$, a spectral-integral check for off-shell $a\to Z^*\gamma$ changes $\BR(a\to gg)$ by less than $1.4\%$ at $50\GeV$ and below, and reduces it from $0.9997$ to $0.909$ at $75\GeV$ and from $0.432$ to $0.329$ at $100\GeV$, while $a\to W f\bar f'$ adds $0.10\%$ and $1.33\%$ to the simulated total width at $125$ and $150\GeV$, respectively.

\begin{figure}[t]
\centering
\includegraphics[width=0.96\columnwidth]{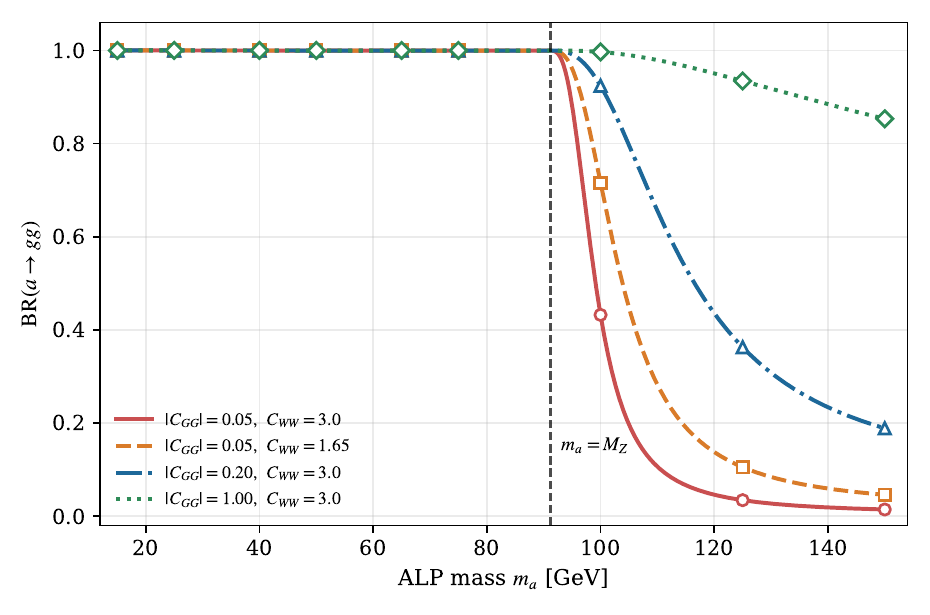}
\caption{Digluon branching fraction from Eq.~\eqref{eq:br_agg} for four choices of $(|C_{GG}|,C_{WW})$ at $f_a=10\TeV$. Markers indicate the nine simulated masses. The vertical dashed line marks the $a\to Z\gamma$ threshold.}
\label{fig:br_agg}
\end{figure}

Fig.~\ref{fig:br_agg} shows that $\BR(a\to gg)\simeq 1$ at all six masses below $M_Z$, even at $|C_{GG}|=0.05$.
In this regime a smaller gluon coupling reduces the partial width and the total width by nearly the same factor.
The ALP still decays promptly (Appendix~\ref{app:width}), so the hadronic signal from $Z$ decay retains its sensitivity to $C_{WW}$.

Above $M_Z$, the relative strength of the two decays depends on the coupling ratio $r_C\equiv|C_{WW}/C_{GG}|$.
Neglecting the tiny radiative term in Eq.~\eqref{eq:kappa_def}, Eq.~\eqref{eq:br_agg} gives $\Gamma(a\to Z\gamma)/\Gamma(a\to gg) = \kappa(m_a) r_C^2$.
The common $m_a^3/f_a^2$ factor cancels.
The two partial widths are equal at $r_C=1/\sqrt{\kappa}$, which falls from $52.4$ at $100\GeV$ to $11.3$ at $125\GeV$ and $7.24$ at $150\GeV$.
A fixed pair of couplings can thus move from comparable widths to a dominant $Z\gamma$ decay over a narrow mass interval.
At $|C_{GG}|=0.05$ and $|C_{WW}|=3$ ($r_C=60$), the digluon branching fraction falls from $43.2\%$ to $3.4\%$ and $1.4\%$ at these three masses (Table~\ref{tab:widths}).
At $150\GeV$, increasing $|C_{GG}|$ to $2$ at the same $|C_{WW}|$ raises the digluon branching fraction to $95.9\%$.
Searches in $gg$ and $Z\gamma$~\cite{Ding:2024lum} therefore probe complementary coupling ratios at the same mass.

\section{Simulation and event reconstruction}\label{sec:sim}

\subsection{Signal and background simulation}\label{sec:mc}

\begin{figure*}[tbp]
\centering
\begin{tikzpicture}[scale=1.05]
  \begin{scope}[shift={(0,0)}]
    \coordinate (q1) at (0, 2.2);
    \coordinate (q2) at (0, 0.2);
    \coordinate (v1) at (1.3, 1.8);
    \coordinate (v2) at (1.3, 0.6);
    \coordinate (v3) at (2.8, 1.8);
    \coordinate (va) at (4.0, 2.35);
    \coordinate (g0) at (2.8, 0.15);
    \coordinate (ph) at (4.1, 1.15);
    \coordinate (g1) at (5.3, 2.85);
    \coordinate (g2) at (5.3, 1.85);

    \draw[antifermion] (q1) -- (v1) node[pos=0.0, left=2pt] {$\bar{u}$};
    \draw[fermion] (q2) -- (v2) node[pos=0.0, left=2pt] {$u$};
    \draw[fermion] (v2) -- (v1);
    \draw[gluon] (v2) -- (g0) node[right=2pt] {$g$};
    \draw[boson] (v1) -- (v3) node[midway, above=3pt] {$Z^{(*)}$};
    \draw[scalar] (v3) -- (va) node[midway, above left=-1pt] {$a$};
    \draw[boson] (v3) -- (ph) node[right=2pt] {$\gamma$};
    \draw[gluon] (va) -- (g1) node[right=2pt] {$g$};
    \draw[gluon] (va) -- (g2) node[right=2pt] {$g$};

    \node[vtx] at (v1) {};
    \node[vtx] at (v2) {};
    \node[vtx] at (v3) {};
    \node[vtx] at (va) {};
    \node at (2.6, -0.55) {\small (a) Electroweak $aZ\gamma$-mediated topology};
  \end{scope}

  \begin{scope}[shift={(7.4,0)}]
    \coordinate (q1) at (0, 2.2);
    \coordinate (q2) at (0, 0.2);
    \coordinate (v1) at (1.3, 1.8);
    \coordinate (v2) at (1.3, 0.6);
    \coordinate (v3) at (2.8, 1.8);
    \coordinate (va) at (4.0, 2.40);
    \coordinate (ph) at (2.8, 0.10);
    \coordinate (g0) at (4.2, 1.05);
    \coordinate (g1) at (5.3, 2.95);
    \coordinate (g2) at (5.3, 1.95);

    \draw[antifermion] (q1) -- (v1) node[pos=0.0, left=2pt] {$\bar{u}$};
    \draw[fermion] (q2) -- (v2) node[pos=0.0, left=2pt] {$u$};
    \draw[fermion] (v2) -- (v1);
    \draw[boson] (v2) -- (ph) node[right=2pt] {$\gamma$};
    \draw[gluon] (v1) -- (v3) node[midway, above=4pt] {$g^{*}$};
    \draw[scalar] (v3) -- (va) node[midway, above left=-1pt] {$a$};
    \draw[gluon] (v3) -- (g0) node[right=2pt] {$g$};
    \draw[gluon] (va) -- (g1) node[right=2pt] {$g$};
    \draw[gluon] (va) -- (g2) node[right=2pt] {$g$};

    \node[vtx] at (v1) {};
    \node[vtx] at (v2) {};
    \node[vtx] at (v3) {};
    \node[vtx] at (va) {};
    \node at (2.6, -0.55) {\small (b) Strong $aGG$-mediated topology};
  \end{scope}
\end{tikzpicture}
\caption{Representative parton-level Feynman diagrams for the signal process $pp \to a\gamma j$ with subsequent digluon decay $a \to gg$.}
\label{fig:feynman}
\end{figure*}
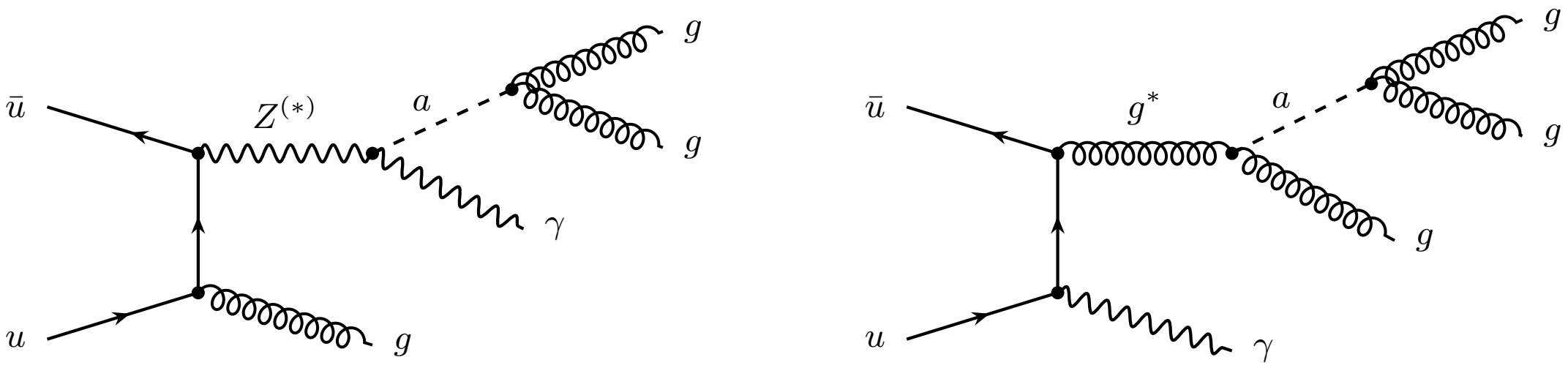

Under Eq.~\eqref{eq:photophobic}, we study associated ALP production with a photon and an additional jet followed by digluon decay,
\begin{equation}
  pp \to a\gamma j, \qquad a \to gg.
  \label{eq:process}
\end{equation}
Fig.~\ref{fig:feynman} shows the two representative parton-level production topologies.
Panel~(a) depicts electroweak $aZ\gamma$-mediated production through an $s$-channel $Z^{(*)}$ boson (on-shell for $m_a < M_Z$ and off-shell above $M_Z$) accompanied by QCD jet radiation.
Panel~(b) depicts strong $aGG$-mediated production with photon radiation from a quark line.
Both mechanisms and all crossing or quark--gluon initial states are generated simultaneously using the \texttt{ALP\_int} Universal FeynRules Output (UFO) model~\cite{Degrande:2011ua,Brivio:2017ije}.
Throughout the simulation we use the on-shell weak mixing angle $s_W^2 = 1 - M_W^2/M_Z^2 = 0.2336991$, corresponding to $\tan^2\theta_W = 0.3049704674$.

Parton-level events are generated at leading order (LO) with \textsc{MadGraph5\_aMC@NLO}~v3.7.1~\cite{Alwall:2014hca}.
For both benchmarks and all SM background processes we use the \textsc{NNPDF3.1~LO} parton distribution functions (PDFs)~\cite{NNPDF:2017mvq}.
The independent low-threshold pairing study in Sec.~\ref{sec:pairing} uses \textsc{NNPDF2.3~LO} with quantum electrodynamics (QED) evolution~\cite{Ball:2012cx}.
Both PDF sets use the strong coupling $\alpha_s(M_Z)=0.130$.\footnote{The LHAPDF set identifiers are 315200 for \textsc{NNPDF3.1~LO} and 247000 for \textsc{NNPDF2.3~LO} with QED evolution.}
Parton showering and hadronization are performed with \textsc{Pythia}~8~\cite{Bierlich:2022frx}.
Detector response is simulated with \textsc{Delphes}~3.5.0~\cite{deFavereau:2013fsa}, using anti-$k_t$ jet clustering~\cite{Cacciari:2008gp} implemented in \textsc{FastJet}~\cite{Cacciari:2011ma}.

\paragraph{Object reconstruction.}
We use the CMS Phase-II detector configuration with an average of 200 pileup interactions per bunch crossing.
PileUp Per Particle Identification (\textsc{PUPPI})~\cite{Bertolini:2014bba} mitigates the contribution from additional interactions.
Photons must have relative isolation below $0.15$.
We cluster anti-$k_t$ jets with radii $R=0.4$ (AK4) and $R=0.8$ (AK8), denoting them by $j$ and $J$, respectively.
Angular distances are $\Delta R=\sqrt{(\Delta\eta)^2+(\Delta\phi)^2}$, where $\eta=-\ln\tan(\theta/2)$ is the pseudorapidity, $\theta$ is the polar angle from the beam axis, and $\phi$ is the azimuth.
To avoid double counting the photon energy, we require $\Delta R_{\gamma j}>0.4$ for AK4 jets and $\Delta R_{\gamma J}>0.8$ for AK8 jets after detector-level overlap removal.
For AK8 jets we reconstruct the Soft Drop mass $\mSD$ with momentum-sharing threshold $z_{\mathrm{cut}}=0.1$ and angular exponent $\beta=0$~\cite{Larkoski:2014wba} and compute the $N$-subjettiness variables $\tau_1$, $\tau_2$, and $\tau_3$~\cite{Thaler:2010tr}.
The AK8 reconstruction threshold is $50\GeV$.
We retain the two gluons from the ALP decay in the event record to evaluate the resolved pairing efficiency.

\begin{table}[t]
\centering
\caption{Parton-level cross sections at $(C_{GG}, C_{WW}) = (1.1, 1.65)$ ($f_a = 10\TeV$, $\pt^\gamma > 100\GeV$, $\pt^j > 20\GeV$) comparing PDF sets and correlated variations of the renormalization and factorization scales $\mu_R=\mu_F=\xi\,\mu_0$, where $\mu_0$ is the default dynamical scale and $\xi$ is the scale factor.
Quoted $\pm$ intervals denote Monte Carlo integration statistical uncertainties.
Relative shifts are computed with respect to the baseline \textsc{NNPDF3.1~LO} ($\xi=1$, labeled `Ref.').}
\label{tab:pdf_scale}
\footnotesize
\resizebox{\columnwidth}{!}{\begin{tabular}{llcc}
\toprule
$m_a$ & PDF / scale & $\sigma$ (pb) & Shift \\
(GeV) & setting & & vs.\ ref. \\
\midrule
$50$  & \textsc{NNPDF2.3~LO} ($\xi=1$)  & $0.06194 \pm 0.00027$ & $-4.2\%$ \\
$50$  & \textsc{NNPDF3.1~LO} ($\xi=1$)  & $0.06469 \pm 0.00030$ & Ref. \\
$50$  & \textsc{NNPDF3.1~NLO} ($\xi=1$) & $0.05923 \pm 0.00031$ & $-8.4\%$ \\
$50$  & \textsc{NNPDF3.1~LO} ($\xi=0.5$)& $0.07542 \pm 0.00033$ & $+16.6\%$ \\
$50$  & \textsc{NNPDF3.1~LO} ($\xi=2.0$)& $0.05731 \pm 0.00026$ & $-11.4\%$ \\
\midrule
$100$ & \textsc{NNPDF2.3~LO} ($\xi=1$)  & $0.05116 \pm 0.00017$ & $-5.4\%$ \\
$100$ & \textsc{NNPDF3.1~LO} ($\xi=1$)  & $0.05405 \pm 0.00027$ & Ref. \\
$100$ & \textsc{NNPDF3.1~NLO} ($\xi=1$) & $0.05007 \pm 0.00016$ & $-7.4\%$ \\
$100$ & \textsc{NNPDF3.1~LO} ($\xi=0.5$)& $0.06282 \pm 0.00028$ & $+16.2\%$ \\
$100$ & \textsc{NNPDF3.1~LO} ($\xi=2.0$)& $0.04712 \pm 0.00023$ & $-12.8\%$ \\
\bottomrule
\end{tabular}}
\end{table}

\paragraph{PDF and scale dependence.}
Table~\ref{tab:pdf_scale} gives the LO rates at $(C_{GG},C_{WW})=(1.1,1.65)$ for the Benchmark~A fiducial selection.
Changing the PDF set from \textsc{NNPDF3.1~LO} to \textsc{NNPDF2.3~LO} reduces the cross section by $4.2\%$ at $50\GeV$ and $5.4\%$ at $100\GeV$.
Using next-to-leading-order (NLO) \textsc{NNPDF3.1} PDFs with the same LO matrix element reduces the rates by $8.4\%$ and $7.4\%$, respectively.
Varying the renormalization and factorization scales together by a factor of two about the default dynamical scale in \textsc{MadGraph5\_aMC@NLO} gives shifts of $-11.4\%$ to $+16.6\%$ at $50\GeV$ and $-12.8\%$ to $+16.2\%$ at $100\GeV$.

\begin{table}[t]
\centering
\caption{Simulated SM background events after MLM matching at $14\TeV$.
Both benchmarks include all three photon slices to account for migration across the photon threshold, while Benchmark~A uses only the upper multijet slice.
For $W\gamma$ and $Z\gamma$ we use the $100\GeV$ samples for A and the $45\GeV$ samples for B.
The index $j_1$ denotes the leading parton.}
\label{tab:backgrounds}
\resizebox{\columnwidth}{!}{\begin{tabular}{llrr}
\toprule
Process & Slice / cut & $N_{\mathrm{matched}}$ & $\sigma_{\mathrm{matched}}$ (pb) \\
\midrule
$\gamma+1,2,3j$ & $\pt^\gamma \in [45,120]\GeV$ & $47{,}348$ & $7{,}895$ \\
$\gamma+1,2,3j$ & $\pt^\gamma \in [120,250]\GeV$ & $24{,}290$ & $286.8$ \\
$\gamma+1,2,3j$ & $\pt^\gamma > 250\GeV$ & $19{,}758$ & $19.23$ \\
$W(q\bar{q}')\gamma+0,1j$ & $\pt^\gamma > 45\GeV$ & $9{,}754$ & $12.27$ \\
$W(q\bar{q}')\gamma+0,1j$ & $\pt^\gamma > 100\GeV$ & $21{,}907$ & $2.318$ \\
$Z(q\bar{q})\gamma+0,1j$ & $\pt^\gamma > 45\GeV$ & $19{,}347$ & $6.961$ \\
$Z(q\bar{q})\gamma+0,1j$ & $\pt^\gamma > 100\GeV$ & $18{,}507$ & $1.243$ \\
QCD $jj+jjj$ & $\pt^{j_1} \in [45,100]\GeV$ & $23{,}563$ & $2.237\times 10^{7}$ \\
QCD $jj+jjj$ & $\pt^{j_1} > 100\GeV$ & $20{,}736$ & $1.212\times 10^{6}$ \\
\midrule
\multicolumn{2}{l}{Total SM background events} & $205{,}210$ & --- \\
\bottomrule
\end{tabular}}
\end{table}

\paragraph{Standard Model backgrounds.}
We match the matrix elements to the parton shower with the MLM prescription~\cite{Mangano:2006rw,Alwall:2007fs}, using a matrix-element separation scale $\texttt{xqcut}=20\GeV$ and a shower matching scale $\texttt{qCut}=30\GeV$.
In total, we simulate $205{,}210$ matched SM background events across the phase-space slices summarized in Table~\ref{tab:backgrounds}.
$\gamma+\mathrm{jets}$ production with up to three partons provides a smooth continuum, and all three generator-level photon momentum intervals are included in both benchmarks so that photons reconstructed above the offline threshold can migrate from below.
Hadronic $W\gamma$ and $Z\gamma$ events with up to one additional parton produce peaks in the same mass range as the signal.

For the multijet background we generate two- and three-parton events in two intervals of leading-parton $\pt$, with a minimum parton $\pt$ of $20\GeV$.
We assign a constant photon misidentification probability of $5\times 10^{-4}$ to the leading central AK4 jet above the photon threshold, remove that jet from the jet collection, and apply the same reconstruction and selection as for photons.
Halving or doubling this misidentification weight shifts the Benchmark~B statistics-only $|C_{WW}|$ limits by roughly $\pm 5\%$ at $25$ and $50\GeV$.

\paragraph{Signal and trigger benchmarks.}
Signal events are generated at nine masses ($15$, $25$, $40$, $50$, $65$, $75$, $100$, $125$, and $150\GeV$).
At each mass and benchmark we generate two proposal samples, the pure gluon-induced sample $S_{GG}$ with $(C_{GG},C_{WW})=(1.0,0.0)$ and the mixed electroweak-rich sample $S_{WW}$ with $(C_{GG},C_{WW})=(0.05,3.0)$.
The generator-level fiducial cuts are $\pt^j > 20\GeV$, $|\eta_\gamma|<2.5$, $|\eta_j|<5.0$, $\Delta R_{jj}>0.4$, and $\Delta R_{\gamma j}>0.4$.
For each mass, production mode, and benchmark, we shower $5{,}000$ unweighted events with \textsc{Pythia}~8 and simulate the detector response.
We require $|\eta|<2.5$ for reconstructed photons and jets.
The two idealized offline selections are defined as follows.
\begin{itemize}
  \item Benchmark~A (conventional readout) requires $\pt^\gamma>100\GeV$ at generation and $\pt^\gamma>120\GeV$ offline, with AK4 and AK8 jet thresholds of $30$ and $100\GeV$, respectively.
  \item Benchmark~B (data scouting) requires $\pt^\gamma>45\GeV$ at generation and $\pt^\gamma>50\GeV$ offline, with AK4 and AK8 jet thresholds of $20$ and $60\GeV$, respectively.
\end{itemize}
These selections do not model prescales, online resolution, or trigger turn-on curves~\cite{CMS:EXO24027,CMS:scout}.
Instead, Benchmarks~A and~B serve to quantify the physics trade-offs of lowering the photon and jet thresholds across masses and interactions, and they overlap in phase space so they are never combined statistically.

\subsection{Mass-independent dijet pairing}\label{sec:pairing}

\begin{figure*}[tbp]
\centering
\includegraphics[width=0.98\textwidth]{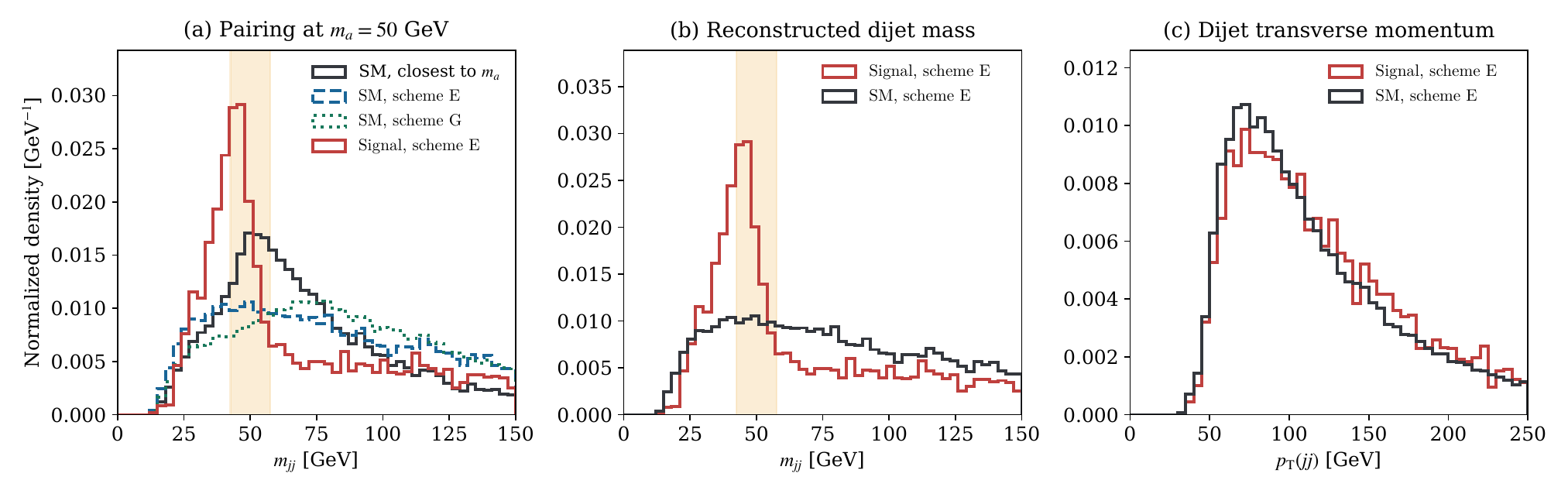}
\caption{Reconstructed dijet mass $m_{jj}$ and transverse momentum $\pt(jj)$ at $m_a=50\GeV$ in the low-threshold pairing study. (a) The SM $\gamma+\mathrm{jets}$ mass spectrum for the pair closest to $m_a$ and for schemes E and G of Table~\ref{tab:pairing}. The red curve shows the signal for scheme E. (b) Signal and SM background dijet mass spectra for scheme E. (c) Signal and SM background distributions in $\pt(jj)$ for scheme E. Each distribution is normalized to unit area over the plotted range. The shaded band spans $42.5$--$57.5\GeV$. The signal shown has $(C_{GG},C_{WW})=(1.1,1.65)$.}
\label{fig:pairing}
\end{figure*}

A resolved $a\to gg$ decay produces two jets in addition to the recoil jet.
We denote the pseudorapidity difference of the two candidate jets by $\Delta\eta_{jj}=\eta_{j_1}-\eta_{j_2}$.
With three to five jets there are three to ten possible pairs.
Choosing the pair closest to the trial mass $m_a$ preferentially moves continuum events into the search window, as illustrated in Fig.~\ref{fig:pairing}(a).
We quantify the local structure of the SM spectrum by
\begin{equation}
  R_{\mathrm{peak}} \equiv \frac{N_{\mathrm{in}}}{(N_{\mathrm{lo}} + N_{\mathrm{hi}})/2},
  \label{eq:rpeak}
\end{equation}
where $N_{\mathrm{in}}$ is the SM background yield inside the $\pm 15\%$ window around $m_a$, and $N_{\mathrm{lo}}$ and $N_{\mathrm{hi}}$ are the yields in the adjacent lower and upper $\pm[15\%, 45\%]$ sidebands.
For a locally linear spectrum the three equal-width intervals give $R_{\mathrm{peak}}=1$.
With closest-mass pairing we find $R_{\mathrm{peak}}=1.40$, $2.33$, and $2.73$ at $50$, $75$, and $100\GeV$, respectively.

\begin{table*}[tbp]
\centering
\caption{Seven pairing rules evaluated on the same low-threshold samples. The headings give $m_a$ in GeV. We count candidates in a $\pm 15\%$ mass window after pairing. For the signal we average the efficiencies at $C_{GG}=\pm 1.1$, $C_{WW}=1.65$ and use the positive-sign cross section. The background is SM $\gamma+\mathrm{jets}$. Scheme G counts each pair satisfying $|\Delta\eta_{jj}|<1.2$ among the three leading jets. The other schemes select one pair per event. $S$ and $B$ are the signal and background yields in the window. The largest $S/B$ at each mass is in bold. The recoil score $Q$ is defined in Eq.~\eqref{eq:recoil}, and $m_{jj\gamma}$ is the invariant mass of the pair and the photon.}
\label{tab:pairing}
\small
\begin{tabular*}{\textwidth}{@{\extracolsep{\fill}}clrrrrrr@{}}
\toprule
Scheme & Pairing rule & \multicolumn{3}{c}{$10^5\,S/B$} & \multicolumn{3}{c}{$R_{\mathrm{peak}}$ (SM)} \\
\cmidrule(lr){3-5}\cmidrule(lr){6-8}
 & & 50 & 75 & 100 & 50 & 75 & 100 \\
\midrule
A & Minimum $\Delta R_{jj}$ & 8.46 & 6.39 & 6.28 & 1.078 & 1.053 & 0.880 \\
B & Minimum $Q$ & 9.24 & 6.58 & 6.21 & 1.056 & 1.076 & 0.973 \\
C & Minimum $Q+\Delta R_{jj}/\pi$ & 8.73 & 6.58 & 6.44 & 1.080 & 1.061 & 0.886 \\
D & Two leading jets & 6.98 & 4.32 & 3.54 & 0.869 & 1.081 & 1.191 \\
E & Maximum $\pt(jj)$ & \textbf{10.47} & \textbf{7.81} & \textbf{7.03} & 1.058 & 1.051 & 0.926 \\
F & Minimum $|m_{jj\gamma}-M_Z|$ & 7.38 & 4.77 & 4.87 & 0.954 & 1.400 & 0.916 \\
G & Leading three jets, $|\Delta\eta_{jj}|<1.2$ & 8.05 & 5.58 & 5.51 & 0.996 & 1.208 & 1.040 \\
\bottomrule
\end{tabular*}
\end{table*}

We compare seven pairing rules that are independent of the trial ALP mass (Table~\ref{tab:pairing}).
The comparison requires a photon with $\pt^\gamma>10\GeV$ and at least three AK4 jets with $\pt>20\GeV$.
All objects satisfy $|\eta|<2.5$, and each jet is separated from the photon by $\Delta R>0.4$.
We consider at most the five leading jets.
For schemes B and C, the recoil system $r$ consists of the photon and the leading jet outside the pair.
We define the recoil score and transverse momentum asymmetry by
\begin{align}
 Q(X,r)&=0.7\,A_{\pt}(X,r)+0.5\,\frac{|\pi-\Delta\phi(X,r)|}{\pi},\label{eq:recoil}\\
 A_{\pt}(u,v)&=\frac{|\pt(u)-\pt(v)|}{\pt(u)+\pt(v)}.\label{eq:asym}
\end{align}
Here $X=jj$ for a resolved pair, $\Delta\phi(X,r)\in[0,\pi]$ is the azimuthal separation of $X$ and $r$, and $u,v$ denote any two objects or systems.

We choose scheme E, which maximizes $\pt(jj)=|\vec p_{\mathrm{T},1}+\vec p_{\mathrm{T},2}|$.
At fixed jet transverse momenta, this criterion favors jets pointing in the same transverse direction, as expected for the daughters of a boosted ALP, while allowing the hardest jet in the event to be the recoil jet.
Scheme E gives the highest $S/B$ at all three masses, with $R_{\mathrm{peak}}$ within $8\%$ of unity.
At $50\GeV$, scheme G gives $R_{\mathrm{peak}}=1.00$ but accepts multiple candidates per event, whereas scheme E gives one mass per event and raises $S/B$ by $30\%$ relative to scheme G while retaining a visible signal peak (Fig.~\ref{fig:pairing}).

In an independent set of simulated $\gamma+1,2j$ events with 200 pileup interactions on average, scheme E gives $R_{\mathrm{peak}}=1.01$, $0.76$, and $1.06$, compared with $2.00$, $2.75$, and $2.43$ for closest-mass pairing.
Among the $S_{GG}$ candidates in the mass window, both jets match the two ALP daughter gluons within $\Delta R<0.4$ in $62\%$--$72\%$ of cases across $25$--$100\GeV$.
These comparisons test the pairing rule before the additional kinematic cuts of Sec.~\ref{sec:selection}.

\subsection{Event selection for the mass spectra}\label{sec:selection}

\begin{figure}[!tbp]
\centering
\begin{tikzpicture}[
  font=\footnotesize,
  box/.style={rectangle, draw=black, line width=0.7pt, rounded corners=2pt, align=center, inner sep=3.2pt},
  dec/.style={rectangle, draw=black, dashed, line width=0.7pt, fill=black!5, align=center, inner sep=3.2pt},
  sr/.style={rectangle, draw=black, line width=0.8pt, fill=black!10, rounded corners=2pt, align=center, inner sep=3pt},
  arr/.style={-{Stealth[length=4pt,width=3pt]}, line width=0.7pt}
]
\node[box, text width=7.5cm] (pre) at (0,0) {\textbf{Isolated photon and cleaned jets}\\$\pt^\gamma>120\GeV$ (A) or $\pt^\gamma>50\GeV$ (B)};
  \node[dec, text width=7.5cm] (d1) at (0,-1.35) {AK8 jet with $-7<\rho<-2$ and a recoil jet?};
  \node[box, text width=3.5cm] (boost) at (-1.98,-2.98) {\textbf{Boosted}\\Minimize $Q(J,r)$\\$\tauDDT<0.05$\\$m_{\mathrm{cand}}=\mSD$};
  \node[dec, text width=3.5cm] (d2) at (1.98,-2.68) {At least three AK4 jets?};
  \node[box, text width=3.5cm] (res) at (1.98,-4.37) {\textbf{Resolved}\\Maximize $\pt(jj)$ (E)\\$|\Delta\eta_{jj}|<1.2$, $A_{\pt}<0.5$\\$m_{\mathrm{cand}}=m_{jj}$};
  \node[dec, text width=7.5cm] (dz) at (0,-6.05) {$m_a<M_Z$ and $|m(a_{\mathrm{cand}},\gamma)-M_Z|<15\GeV$?};
  \node[sr, text width=3.5cm] (srz) at (-1.98,-7.32) {\textbf{$Z$ region}\\Enriched in $Z\to a\gamma$};
  \node[sr, text width=3.5cm] (src) at (1.98,-7.32) {\textbf{Continuum region}\\All other selected events};

  \draw[arr] (pre) -- (d1);
  \draw[arr] (d1.south -| boost.north) -- node[left, font=\scriptsize] {Yes} (boost.north);
  \draw[arr] (d1.south -| d2.north) -- node[right, font=\scriptsize] {No} (d2.north);
  \draw[arr] (d2) -- node[right, font=\scriptsize] {Yes} (res);
\draw[arr] (boost.south) -- node[left, font=\scriptsize] {Pass} (boost.south |- dz.north);
  \draw[arr] (res.south) -- node[right, font=\scriptsize] {Pass} (res.south |- dz.north);
  \draw[arr] (dz.south -| srz.north) -- node[left, font=\scriptsize] {Yes} (srz.north);
\draw[arr] (dz.south -| src.north) -- node[right, font=\scriptsize] {No} (src.north);
\end{tikzpicture}
\caption{Cut-based selection used to construct all signal and background spectra for the expected limits, coupling contours, and production-origin shape tests. The topology is assigned before the cuts inside each branch. Events failing the requirements of their branch are discarded. The two topologies enter the likelihood as separate channels in each region. $a_{\mathrm{cand}}$ denotes the reconstructed ALP candidate and $m_{\mathrm{cand}}$ its mass.}
\label{fig:cat_flow}
\end{figure}
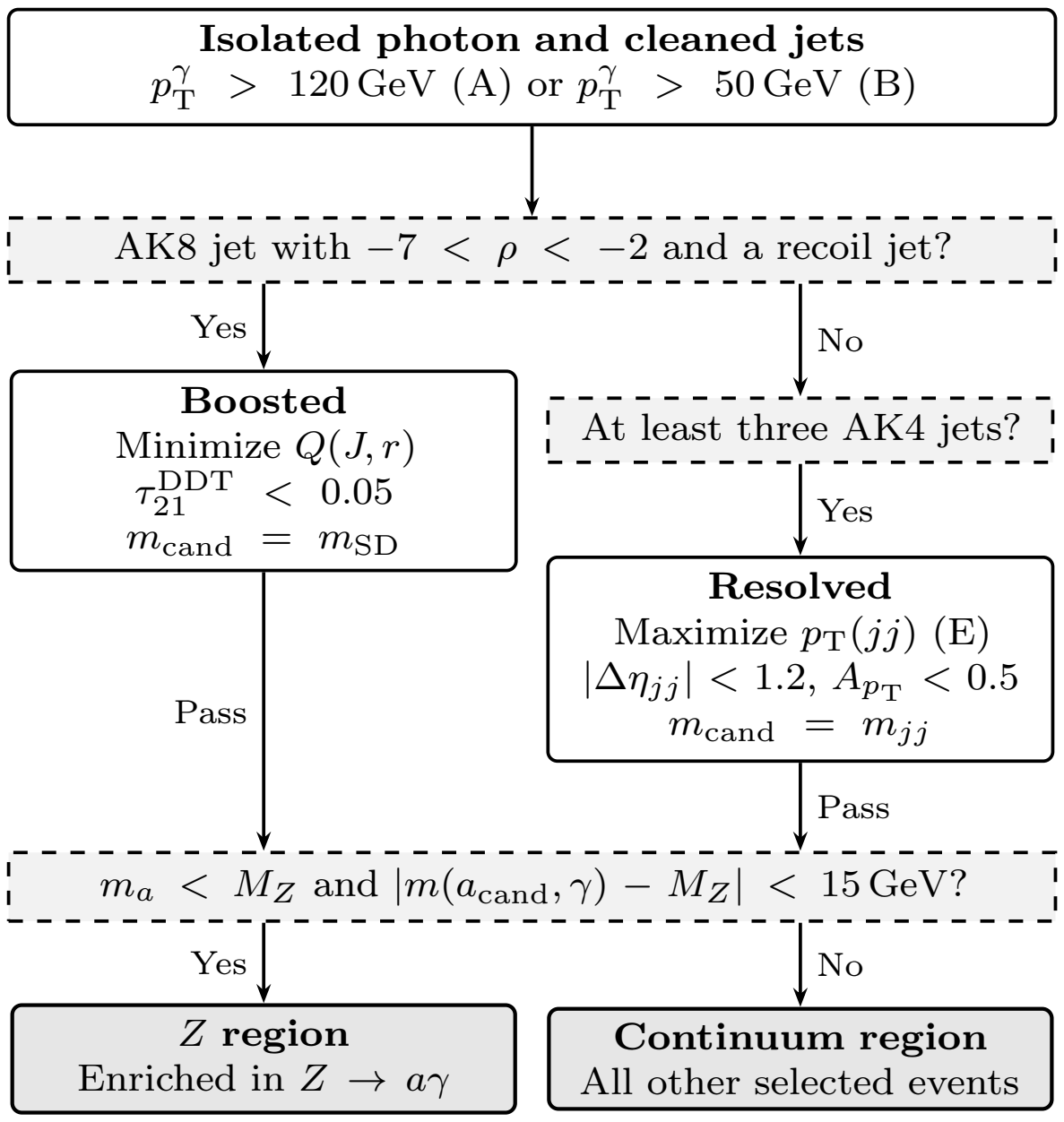

The angular separation between the two decay gluons scales approximately as $\Delta R_{gg} \sim 2m_a/\pt(a)$.
Even at a fixed ALP mass, strongly boosted decays merge into a single large-radius (AK8) jet with two-prong substructure, whereas less boosted decays are reconstructed as two resolved small-radius (AK4) jets.
We reconstruct both topologies at every mass and assign each event to at most one channel (Fig.~\ref{fig:cat_flow}).

\paragraph{Boosted topology.}
We first look for an AK8 jet $J$ with $-7<\rho<-2$, where $\rho=\ln(\mSD^2/\pt^2)$ uses the transverse momentum of $J$, and an associated jet.
We take the leading other AK8 jet as the associated jet or, if none is present, the leading AK4 jet with $\Delta R(j,J)>0.8$.
We combine this associated jet with the photon to form the recoil system $r$.
Among eligible candidates we select the jet that minimizes $Q(J,r)$ in Eq.~\eqref{eq:recoil} and use $m_{\mathrm{cand}}=\mSD$.

To identify two-prong decays, we use the ratio $\tau_{21}=\tau_2/\tau_1$.
We subtract its fitted dependence on $\rho$ and $\pt$ in background events using the designed decorrelated tagger (DDT) method~\cite{Dolen:2016kst},
\begin{equation}
  \tauDDT = \tau_{21} - \left(\beta_0 + \beta_1 \rho + \beta_2 \ln\frac{\pt}{100\GeV}\right).
  \label{eq:ddt}
\end{equation}
A cross-section-weighted least-squares fit to the boosted SM background yields $(\beta_0,\beta_1,\beta_2) = (0.4473,\allowbreak -0.0584,\allowbreak -0.0999)$ in Benchmark~A and $(0.4881,\allowbreak -0.0441,\allowbreak -0.0605)$ in Benchmark~B.
These fixed coefficients are then applied to all signal and background events.
We retain boosted events with $\tauDDT<0.05$.

\paragraph{Resolved topology.}
Events without a viable boosted candidate and recoil enter the resolved channel if they contain at least three clean AK4 jets.
We first select the pair with the largest vector transverse momentum among the five leading jets, or all jets if fewer are present (scheme E).
We then require
\begin{equation}
 |\Delta\eta_{jj}|<1.2,\qquad A_{\pt}(j_1,j_2)<0.5 .\label{eq:resolvedcuts}
\end{equation}
Here $j_1$ and $j_2$ are the selected jets.
The asymmetry cut requires the softer jet to carry more than one third of the harder jet's transverse momentum, which suppresses combinations of a hard recoil jet with soft radiation.
The selected pair supplies $m_{\mathrm{cand}}=m_{jj}$ for both signal and background.

\paragraph{Photon--candidate invariant mass.}
Both diagrams in Fig.~\ref{fig:feynman} give a peak at $m_{\mathrm{cand}}\simeq m_a$.
An on-shell $Z\to a\gamma$ decay imposes a second constraint, $m(a_{\mathrm{cand}},\gamma)\simeq M_Z$, where $a_{\mathrm{cand}}$ denotes the reconstructed ALP (using its reconstructed $\pt$, $\eta$, $\phi$, and mass $\mSD$ in the boosted branch).
A photon radiated from a quark line has no such mass constraint.
For $m_a<M_Z$ we therefore split each topology into a $Z$ region, $|m(a_{\mathrm{cand}},\gamma)-M_Z|<15\GeV$, and a continuum region containing the remaining events.
The continuum region retains gluon-induced production, off-shell electroweak production, and on-shell decays reconstructed outside the window.
For $m_a>M_Z$ we use a single inclusive mass spectrum per topology.

\subsection{Event selection with boosted decision trees}\label{sec:mva}

The high continuum rate at low masses motivates a separate study of boosted decision trees (BDTs) in Benchmark~A using a representative subset of the simulated SM background.
We evaluate the effect of the classifier cut on the signal-to-background ratio $S_{GG}/B$ and the background mass spectrum, where $S_{GG}$ and $B$ are the gluon-induced signal and background yields in a $\pm 15\%$ mass window.

\begin{figure*}[tbp]
\centering
\includegraphics[width=0.96\textwidth]{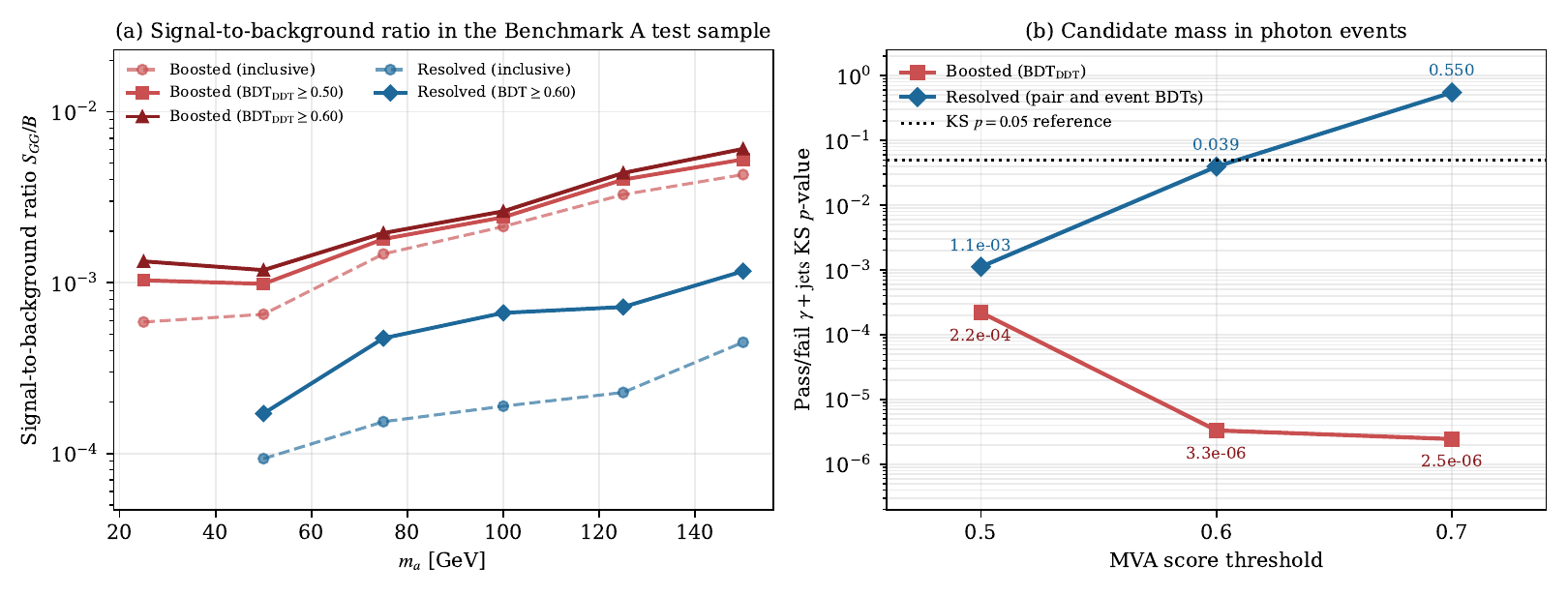}
\caption{BDT performance on the independent Benchmark~A test sample. (a) Gluon-induced $S_{GG}/B$ before and after a cut on the event score, using the mass-decorrelated score $\bdtDDT$ for boosted events and the event BDT after pair selection for resolved events. (b) Kolmogorov--Smirnov (KS) $p$-values comparing candidate masses above and below each score threshold in $\gamma+\mathrm{jets}$ events with $120<\pt^\gamma<250\GeV$ at generation.}
\label{fig:mva}
\end{figure*}

\begin{table*}[tbp]
\centering
\caption{Benchmark~A classifier study for $C_{GG}=1$, $C_{WW}=0$. Inclusive and selected yields refer to the same test sample before and after the event-score cut. The resolved sample uses the pair classifier in both cases. We quote the signal-to-background ratio in the mass window, the counting estimate $\mathcal{S}_{\mathrm{stat}}^{GG}=S_{GG}/\sqrt{S_{GG}+B}$ at $3\abinv$, and the mass-distribution test of Fig.~\ref{fig:mva}(b). $D$ is the maximum absolute difference between the two empirical cumulative distributions and $p$ is the corresponding KS $p$-value.}
\label{tab:mva}
\footnotesize
\begin{tabular}{llcccc}
\toprule
Category & $m_a$ & Score cut & $S_{GG}/B$ & $\mathcal{S}_{\mathrm{stat}}^{GG}$ & Pass/fail KS test \\
 & (GeV) & & (Incl.\ / Cut) & (Incl.\ / Cut) & ($D$ / $p$ at Cut) \\
\midrule
Boosted  & $25$  & $\ge 0.60$ & $(0.59 / 1.33)\times 10^{-3}$ & $4.05 / 5.86$ & $0.149 / 3.3\times 10^{-6}$ \\
$\bdtDDT$               & $50$  & $\ge 0.60$ & $(0.65 / 1.18)\times 10^{-3}$ & $4.12 / 5.34$ & $0.149 / 3.3\times 10^{-6}$ \\
                       & $75$  & $\ge 0.60$ & $(1.47 / 1.95)\times 10^{-3}$ & $5.80 / 6.31$ & $0.149 / 3.3\times 10^{-6}$ \\
                       & $125$ & $\ge 0.50$ & $(3.28 / 4.01)\times 10^{-3}$ & $6.15 / 6.74$ & $0.160 / 2.2\times 10^{-4}$ \\
                       & $150$ & $\ge 0.60$ & $(4.29 / 6.07)\times 10^{-3}$ & $5.69 / 6.36$ & $0.149 / 3.3\times 10^{-6}$ \\
\midrule
Resolved & $75$  & $\ge 0.60$ & $(1.54 / 4.73)\times 10^{-4}$ & $0.70 / 0.97$ & $0.183 / 0.039$ \\
Event BDT              & $100$ & $\ge 0.60$ & $(1.89 / 6.65)\times 10^{-4}$ & $0.79 / 1.35$ & $0.183 / 0.039$ \\
                       & $125$ & $\ge 0.70$ & $(2.28 / 7.31)\times 10^{-4}$ & $0.73 / 1.14$ & $0.117 / 0.550$ \\
                       & $150$ & $\ge 0.70$ & $(4.48 / 13.8)\times 10^{-4}$ & $1.02 / 1.51$ & $0.117 / 0.550$ \\
\bottomrule
\end{tabular}
\end{table*}

We train \textsc{XGBoost} classifiers~\cite{Chen:2016btl} using all nine signal masses and the simulated SM background processes.
We split events into $60\%$ for training and $40\%$ for testing, keeping all pairs from an event together.
We fit the substructure correction and classifiers on the training sample and scale test yields by the inverse test fraction for each process and signal mass.
For resolved events, a pair BDT identifies the most likely gluon pair with a test area under the receiver operating characteristic curve (AUC) of $0.8724$, and a second event-level BDT excluding $m_{jj}$ achieves a weighted test AUC of $0.7616$.
For boosted events we reduce the mass dependence of the event score by subtracting a fitted quadratic polynomial $P_2(m_{\mathrm{cand}})$ and the weighted median of the residuals $\mathrm{med}_{\mathrm{BG}}$,
\begin{equation}
  \bdtDDT = 0.50 + \big[\mathrm{BDT} - P_2(m_{\mathrm{cand}}) - \mathrm{med}_{\mathrm{BG}}\big].
  \label{eq:bdt_ddt}
\end{equation}
The corrected score achieves a weighted test AUC of $0.7648$, compared with $0.7885$ for the raw score.

Fig.~\ref{fig:mva} and Table~\ref{tab:mva} show the gains relative to the inclusive selection in each topology.
At $25\GeV$, the boosted selection raises $S_{GG}/B$ by a factor of $2.3$ (from $0.59\times 10^{-3}$ to $1.33\times 10^{-3}$), and at $100\GeV$ the resolved selection raises $S_{GG}/B$ by a factor of $3.5$ (from $1.89\times 10^{-4}$ to $6.65\times 10^{-4}$).
At $\bdtDDT\ge 0.60$, however, boosted photon events in Fig.~\ref{fig:mva}(b) exhibit a residual shape difference between passing and failing events (KS statistic $D=0.149$, $p=3.3\times 10^{-6}$).
Using the BDTs in the likelihood would require post-classification templates and validated sideband fits for both benchmarks.
We therefore use the cut-based selection of Fig.~\ref{fig:cat_flow} on the full set of simulated SM background events for all likelihood projections, while Table~\ref{tab:mva} quantifies the $S_{GG}/B$ gains achievable with multivariate tagging alone.

\section{Expected sensitivity at the HL-LHC}\label{sec:results}

\subsection{Statistical framework and fiducial cross-section limits}\label{sec:cls}

\begin{figure*}[tbp]
\centering
\includegraphics[width=0.96\textwidth]{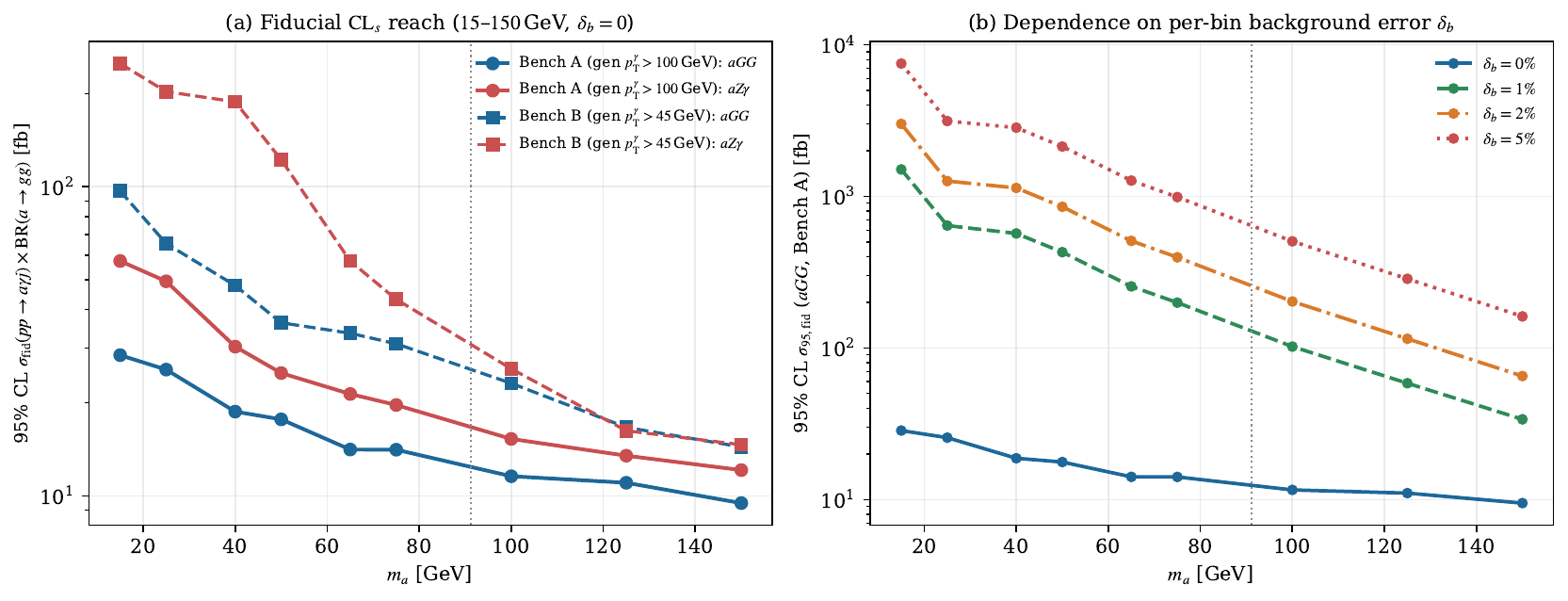}
\caption{Expected $95\%$ CL upper limits on $\sigma_{\mathrm{fid}}(pp\to a\gamma j)\times\BR(a\to gg)$ from the cut-based mass spectra at $14\TeV$ and $3\abinv$. (a) Statistics-only limits for pure gluon-induced ($aGG$, blue) and pure electroweak ($aZ\gamma$, red) production. The generator-level photon thresholds are $100\GeV$ for A and $45\GeV$ for B, and the dotted vertical line marks $M_Z$. (b) Dependence of the gluon-induced limit in Benchmark~A on the local per-bin background uncertainty $\delta_b$.}
\label{fig:cls}
\end{figure*}

\begin{table*}[tbp]
\centering
\caption{Expected $95\%$ CL upper limits on the fiducial cross section times $\BR(a\to gg)$ in fb, combining the channels of Fig.~\ref{fig:cat_flow}. The superscripts $aGG$ and $aZ\gamma$ on $\sigma_{95,\mathrm{fid}}$ identify the pure production templates $G$ and $W$. The three nonzero $\delta_b$ columns refer to gluon-induced production in A. The final column gives the ratio of fiducial signal cross sections between Benchmarks~B and~A for pure $aGG$ and $aZ\gamma$ production.}
\label{tab:cls}
\resizebox{\textwidth}{!}{\begin{tabular}{ccccccccc}
\toprule
$m_a$ & \multicolumn{5}{c}{Benchmark~A (gen $>100$, off $>120\GeV$)} & \multicolumn{2}{c}{Bench~B (gen $>45$, off $>50\GeV$)} & $\sigma_{\mathrm{fid}}^{\mathrm{B}} / \sigma_{\mathrm{fid}}^{\mathrm{A}}$ \\
\cmidrule(lr){2-6}\cmidrule(lr){7-8}
(GeV) & $\sigma_{95,\mathrm{fid}}^{aGG}(\delta_b\!=\!0)$ & $\delta_b=1\%$ & $\delta_b=2\%$ & $\delta_b=5\%$ & $\sigma_{95,\mathrm{fid}}^{aZ\gamma}(\delta_b\!=\!0)$ & $\sigma_{95,\mathrm{fid}}^{aGG}(\delta_b\!=\!0)$ & $\sigma_{95,\mathrm{fid}}^{aZ\gamma}(\delta_b\!=\!0)$ & ($aGG$ / $aZ\gamma$) \\
\midrule
$15$  & $28.5$ & $1{,}506$ & $3{,}010$ & $7{,}522$ & $57.5$ & $96.9$ & $250.3$ & $3.81\times / 11.07\times$ \\
$25$  & $25.6$ & $642.3$   & $1{,}263$ & $3{,}141$ & $49.4$ & $65.5$ & $203.1$ & $3.75\times / 10.49\times$ \\
$40$  & $18.7$ & $569.6$   & $1{,}137$ & $2{,}842$ & $30.4$ & $47.9$ & $188.2$ & $3.61\times / 7.78\times$ \\
$50$  & $17.7$ & $428.9$   & $854.2$   & $2{,}133$ & $25.0$ & $36.3$ & $122.3$ & $3.49\times / 4.97\times$ \\
$65$  & $14.1$ & $254.8$   & $508.9$   & $1{,}272$ & $21.4$ & $33.6$ & $57.5$  & $3.39\times / 2.35\times$ \\
$75$  & $14.1$ & $199.3$   & $396.6$   & $990.1$   & $19.7$ & $31.1$ & $43.2$  & $3.35\times / 1.83\times$ \\
$100$ & $11.6$ & $102.2$   & $202.7$   & $505.5$   & $15.3$ & $23.1$ & $25.8$  & $3.23\times / 1.52\times$ \\
$125$ & $11.0$ & $58.5$    & $115.0$   & $286.1$   & $13.5$ & $16.7$ & $16.2$  & $3.06\times / 1.38\times$ \\
$150$ & $9.5$  & $33.8$    & $65.3$    & $161.6$   & $12.1$ & $14.4$ & $14.6$  & $2.99\times / 1.29\times$ \\
\bottomrule
\end{tabular}}
\end{table*}

We use the cut-based channels of Sec.~\ref{sec:selection} for all expected limits, coupling contours, and production-origin shape tests.
Each channel contributes a spectrum in $m_{\mathrm{cand}}$ with 39 bins of width $5\GeV$ between $5$ and $200\GeV$, normalized to $3\abinv$.

To reduce Monte Carlo fluctuations in the continuum ($\gamma+\mathrm{jets}$ and multijet events with a misidentified photon), we fit the populated sideband bins, excluding every bin that overlaps the interval $[0.85m_a,1.15m_a]$ by a nonzero width.
We use a cubic polynomial in the logarithm of the mass,
\begin{equation}
  \ln B_{\mathrm{cont}}(m) = \sum_{k=0}^{3} c_k \left[\ln\!\left(\frac{m}{x_0}\right)\right]^k,
  \label{eq:logpoly}
\end{equation}
where $B_{\mathrm{cont}}(m)$ is the fitted continuum yield in the bin centered at $m$, $x_0$ is the median mass of the fitted continuum bins, and $c_k$ are free fit coefficients.
We use a quadratic polynomial when fewer than ten sideband bins are populated and retain the raw simulated histograms in sparsely populated $Z$ regions.
We interpolate only between the outermost fitted bins and keep the simulated yields elsewhere, then add the simulated $W\gamma$ and $Z\gamma$ spectra directly to preserve the physical vector-boson peaks.
We fit each benchmark separately because the jet thresholds and substructure selections alter the reconstructed spectra.

For expected counts $n_i$ and a test signal $T_i$ on total modeled background $B_i$, we define the profiled Poisson deviance
\begin{align}
  \mathcal{D}(T;n) &= \min_{\boldsymbol{\eta}}\sum_{i}\left\{2\left[\lambda_i - n_i + n_i\ln\frac{n_i}{\lambda_i}\right] + \eta_i^2\right\}, \nonumber\\
  \lambda_i &= B_i + T_i + \delta_b B_i \eta_i > 0.
  \label{eq:deviance}
\end{align}
The nuisance parameters $\eta_i$ model independent Gaussian fluctuations of fractional size $\delta_b$ in each mass bin, equivalent to the \texttt{staterror} modifier in \textsc{pyhf}~\cite{Heinrich:2021gyp}.
At each mass and benchmark, we fix a common bin support consisting of all bins with $B_i\ge 1$ where either generated proposal spectrum exceeds $1\%$ of its own maximum across channels.
This unified support retains at least $96.2\%$ of $G$ and $95.9\%$ of $W$ across all 18 mass--benchmark configurations and is held fixed across couplings, relative sign, and $\delta_b$.

Because on-shell $Z\to a\gamma$ and gluon-induced production populate different recoil spectra and have distinct selection efficiencies, a single simulated sample cannot be rescaled across the $(C_{GG},C_{WW})$ plane.
We instead combine the $S_{GG}$ and $S_{WW}$ samples through event-level matrix-element multiple-importance-sampling reweighting~\cite{Veach:1995} over all 12 light-flavor partonic channels to construct signed production templates $(G_i,W_i,I_i)$ in each bin $i$.
In the narrow-width approximation, the expected signal yield for arbitrary couplings is
\begin{align}
  S_i(C_{GG}, C_{WW}) &= \BR(a\to gg)\big(
    C_{GG}^2 G_i + C_{WW}^2 W_i \nonumber\\
  &\quad + C_{GG} C_{WW} I_i
  \big),
  \label{eq:signed_signal}
\end{align}
where $\BR(a\to gg)$ follows from Eq.~\eqref{eq:br_agg}.
The reweighting kernels and closure checks against independent mixed simulations are given in Appendix~\ref{app:bootstrap}.

We obtain expected $95\%$ confidence level (CL) upper limits on the fiducial rate $\sigma_{95,\mathrm{fid}}=[\sigma_{\mathrm{fid}}(pp\to a\gamma j)\,\BR(a\to gg)]_{95}$ using background-only Asimov data ($n_i=B_i$) and the one-sided asymptotic $\mathrm{CL}_s$ threshold $q_{\mu,A}=\mathcal{D}(\mu S;B)=3.8415$~\cite{Cowan:2010js}.
Setting $\delta_b=0$, $1\%$, $2\%$, and $5\%$ tests the sensitivity to local continuum shape precision (Appendix~\ref{app:syst}).
Fig.~\ref{fig:cls} and Table~\ref{tab:cls} give the resulting fiducial limits for the pure $G$ and $W$ templates.
With statistical uncertainties alone, the gluon-induced limits span $9.5$--$28.5\fb$ in A and $14.4$--$96.9\fb$ in B, while the pure electroweak limits span $12.1$--$57.5\fb$ in A and $14.6$--$250.3\fb$ in B.
The dependence on $\delta_b$ is steepest at low mass, where the continuum is largest (Fig.~\ref{fig:cls}(b)).
Increasing $\delta_b$ from $0$ to $1\%$ raises the gluon-induced limit in A from $28.5$ to $1{,}506\fb$ at $15\GeV$, compared with $9.5$ to $33.8\fb$ at $150\GeV$.

\subsection{Kinematic thresholds and experimental bounds}\label{sec:contours}

Using the signed signal model in Eq.~\eqref{eq:signed_signal} on the same common bin support, we evaluate both the expected $95\%$ $\mathrm{CL}_s$ exclusion boundary $q_{\mu,A}=\mathcal{D}(S;B)=3.8415$ and the local $5\sigma$ discovery boundary $q_{0,A}=\mathcal{D}(0;B+S)=25$ across $0.05\le |C_{GG}|\le 2$ and $|C_{WW}|\le 3$ for both relative signs $\epsilon=\pm 1$, retaining the $C_{GG}C_{WW}I_i$ interference term in every bin.
Because the integrated interference is small after selection, flipping $\epsilon$ from $+1$ to $-1$ shifts the expected $95\%$ $\mathrm{CL}_s$ intercepts by at most $0.4\%$ along $|C_{GG}|=0.05$ and $1.1\%$ along $|C_{WW}|=3$.

\begin{figure*}[tbp]
\centering
\includegraphics[width=0.96\textwidth]{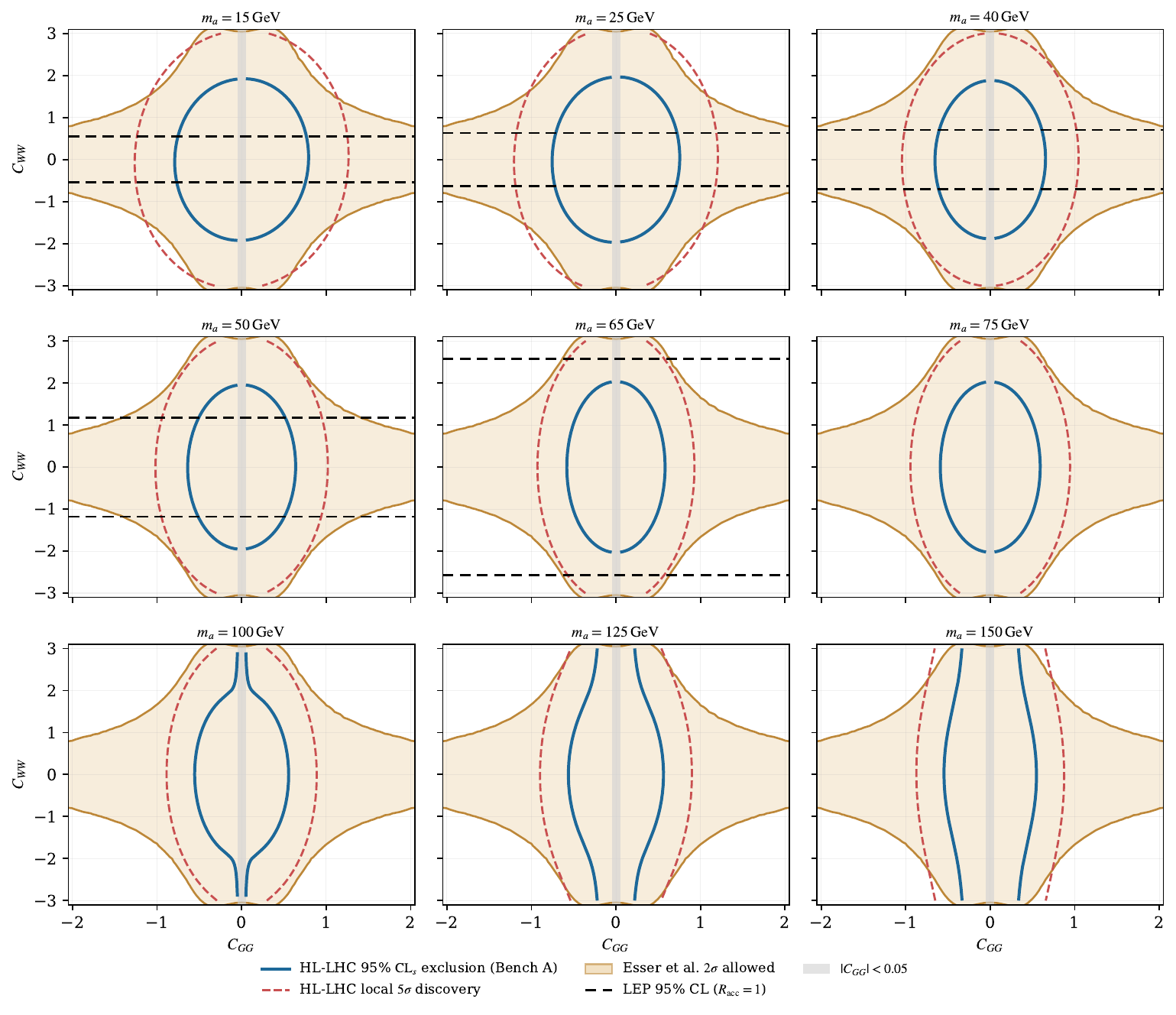}
\caption{Statistics-only coupling sensitivity from the cut-based selection in Benchmark~A ($\pt^\gamma>120\GeV$, $f_a=10\TeV$, $14\TeV$, $3\abinv$). Solid blue and dashed red contours show the expected $95\%$ $\mathrm{CL}_s$ exclusion ($q_{\mu,A}=3.8415$) and local $5\sigma$ discovery ($q_{0,A}=25$), respectively.
Tan shading indicates the $2\sigma$ allowed region from the nonresonant LHC global fit of Esser et al.~\cite{Esser:2025globalfit}.
Black dashed lines show the conditional LEP $95\%$ CL limits for equal efficiencies ($R_{\mathrm{acc}}=1$), using ALEPH at $15\GeV$ and OPAL at $25$--$65\GeV$ (Table~\ref{tab:lep}). Both LEP limits at $75\GeV$ lie outside the plot.
The gray central strip marks $|C_{GG}| < 0.05$.}
\label{fig:contoursA}
\end{figure*}

\begin{figure*}[tbp]
\centering
\includegraphics[width=0.96\textwidth]{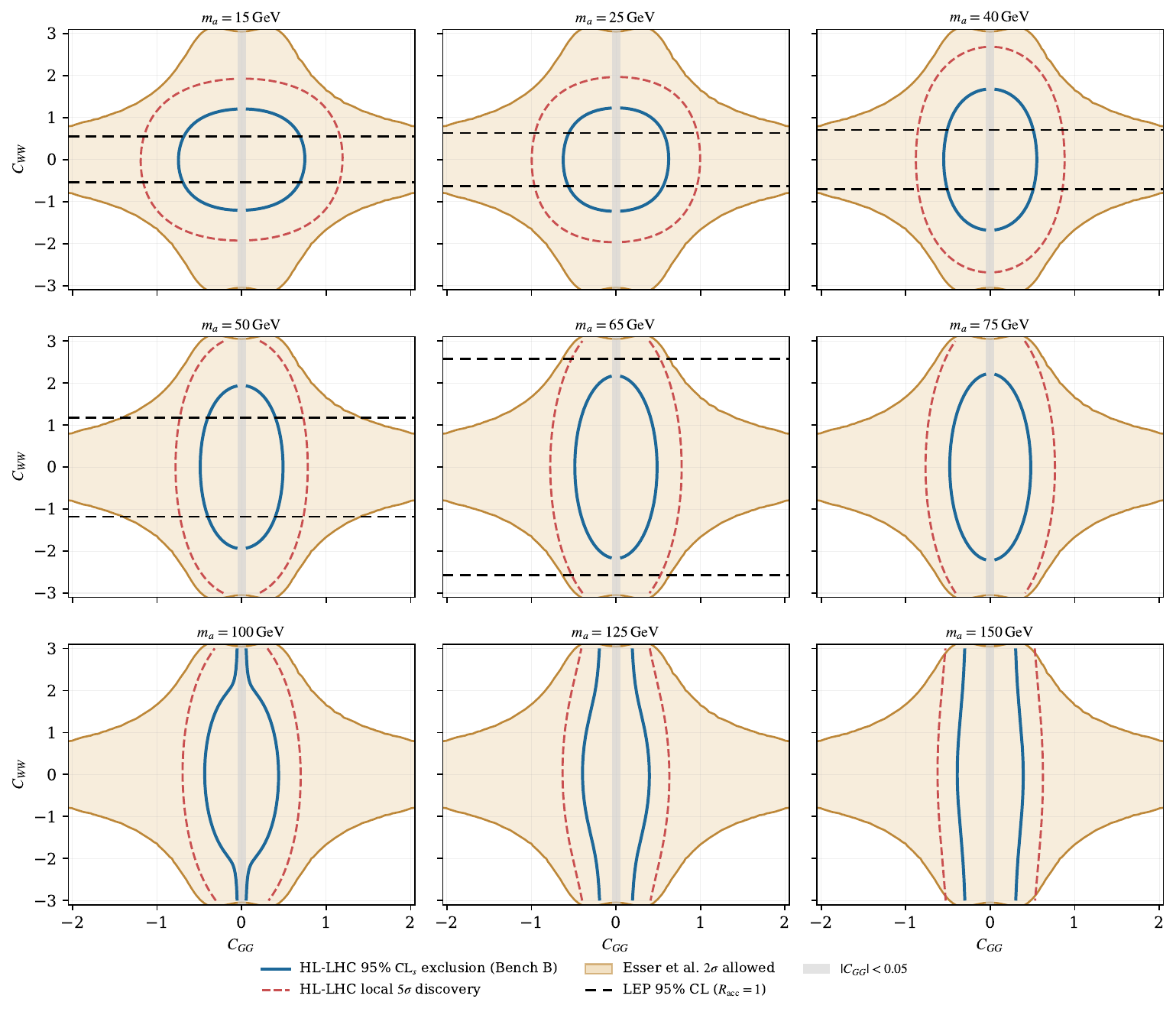}
\caption{Statistics-only coupling sensitivity as in Fig.~\ref{fig:contoursA} for Benchmark~B ($\pt^\gamma>50\GeV$). The lower thresholds extend the reach in $|C_{WW}|$ at $15$--$40\GeV$ and tighten the $|C_{GG}|$ reach across all nine masses. Above the $Z$ pole the contours open at small $|C_{GG}|$ as $a\to Z\gamma$ competes with $a\to gg$.}
\label{fig:contoursB}
\end{figure*}

\paragraph{Photon thresholds and recoil kinematics.}
At $25\GeV$, Benchmark~B admits more continuum background and the pure electroweak fiducial cross section limit rises by a factor of $4.11$, while the fiducial $W$ production cross section grows by a factor of $10.49$ (Table~\ref{tab:cls}).
For an electroweak-dominated signal with $\BR(a\to gg)\simeq 1$, the statistics-only coupling limit scales by approximately $\sqrt{4.11/10.49}\simeq 0.626$, matching the exact mixed-signal ratio $1.230/1.967=0.625$ in Table~\ref{tab:lep}.

This scaling depends directly on the origin of the photon.
In $Z\to a\gamma$, the photon energy in the $Z$ rest frame is $E_\gamma^*=(M_Z^2-m_a^2)/(2M_Z)$.
At LO, the associated jet balances the transverse momentum of the $Z$ boson.
For a given recoil, the photon attains its largest $\pt$ when emitted along the transverse boost in the frame where the $Z$ has zero longitudinal momentum.
A cut $\pt^\gamma>p_0$ with $p_0>E_\gamma^*$ therefore requires
\begin{equation}
  \pt(Z) > \frac{M_Z}{2}
    \left(\frac{p_0}{E_\gamma^*}-\frac{E_\gamma^*}{p_0}\right).
  \label{eq:photon_recoil}
\end{equation}
At $m_a=25\GeV$, $E_\gamma^*=42.2\GeV$, so the offline photon cut alone imposes a minimum recoil of $114\GeV$ in A and $15.6\GeV$ in B.
A photon radiated by a quark has no such two-body constraint.
Lowering the generator threshold from $100$ to $45\GeV$ at $25\GeV$ therefore increases the $W$ and $G$ fiducial cross sections by factors of $10.49$ and $3.75$, respectively.
As $m_a$ approaches $M_Z$, the ordering reverses between $50$ and $65\GeV$, and at $150\GeV$ the respective factors are $1.29$ and $2.99$.

\paragraph{Information in the two reconstructed masses.}
Within the $\pm 30\%$ candidate-mass peak in Benchmark~B, the fraction of the $W$ template entering the $|m(a_{\mathrm{cand}},\gamma)-M_Z|<15\GeV$ category is $12.0\%$ at $15\GeV$ and $9.4\%$ at $25\GeV$, compared with $0.90\%$ and $0.52\%$ for $G$.
Even at $25\GeV$, where $83.9\%$ of generated $W$ events lie within $10\GeV$ of the true $Z$ pole and $61.6\%$ of selected peak events remain near the true pole, most reconstructed candidates still fall outside the $15\GeV$ $Z$ window because a hard recoil jet can enter the ALP candidate.
At $50\GeV$, the reconstructed $Z$-window fractions drop to $0.64\%$ for $W$ and $0.29\%$ for $G$, and at $65$--$75\GeV$ the $W$ fraction vanishes.
Section~\ref{sec:origin} evaluates what this two-mass structure achieves once LEP limits are applied.

\paragraph{External constraints.}
We compare the coupling contours in Figs.~\ref{fig:contoursA} and~\ref{fig:contoursB} with two complementary external measurements.
\begin{enumerate}
  \item The LHC multiboson global fit of Esser et al.~\cite{Esser:2025globalfit} reports a $2\sigma$ photophobic allowed contour in $f_a = 1\TeV$ normalization units $(c_{\tilde{G}}, c_{\tilde{W}})$.
  Rescaling to $f_a = 10\TeV$ via $(C_{GG}, C_{WW}) = (10\,c_{\tilde{G}},\, 10\,c_{\tilde{W}})$ defines the tan-shaded nonresonant allowed region spanning $|C_{GG}| \le 4.56$ and $|C_{WW}| \le 3.14$.
  \item Radiative $Z$ decays at LEP probe $e^+e^-\to Z\to a\gamma$ directly.
  L3 searched for a narrow hadronic resonance recoiling against an isolated photon over $20$--$80\GeV$~\cite{Adriani:1992L3,L3:1996dmt}, setting approximate $95\%$ CL limits on $\sigma(e^+e^-\to S\gamma)\,\BR(S\to q\bar q)$ of $0.60$ and $0.41\pb$ at $25$ and $50\GeV$~\cite{L3:1996dmt}.
  For the coupling comparison we use the published $95\%$ CL upper limits $L_{q\bar q}$ on $\BR(Z\to S\gamma)\,\BR(S\to q\bar q)$ from OPAL~\cite{OPAL:1996} and ALEPH~\cite{ALEPH:1998}, which constrain the decay probability directly without converting a peak cross section.
  Defining the efficiency ratio $R_{\mathrm{acc}}\equiv A(S\to q\bar q)/A(a\to gg)$, equating selected yields gives
  \begin{equation}
   |C_{WW}|^2\,\BR(a\to gg) \leq
   \frac{R_{\mathrm{acc}}\,L_{q\bar q}}{\BR(Z\to a\gamma)\big|_{C_{WW}=1}},
   \label{eq:lep_transfer}
  \end{equation}
  evaluated with Eq.~\eqref{eq:rare_Z} and $\Gamma_Z=2.4952\GeV$.
  ALEPH explicitly studied gluon final states in Sec.~7 of Ref.~\cite{ALEPH:1998} and reported limits very similar to the quark curves, although the $gg$ curve was not plotted.
  We adopt $R_{\mathrm{acc}}=1$ as a conditional reference for each experiment separately and examine the sensitivity to $R_{\mathrm{acc}}\in[0.5,2]$ in Sec.~\ref{sec:origin}.
\end{enumerate}

\subsection{ALP coupling constraints across \texorpdfstring{$M_Z$}{MZ}}\label{sec:physics_contours}

\begin{table*}[tbp]
\centering
\caption{Expected statistics-only ($\delta_b=0$, $\epsilon=+1$) coupling intercepts at $95\%$ $\mathrm{CL}_s$ exclusion ($q_{\mu,A}=3.8415$) and local $5\sigma$ discovery ($q_{0,A}=25$) in Figs.~\ref{fig:contoursA} and~\ref{fig:contoursB} for $f_a=10\TeV$. For each benchmark the first two columns probe pure gluon production ($C_{WW}=0$) and small-$|C_{GG}|$ electroweak production ($|C_{GG}|=0.05$). The third column gives the minimum $|C_{GG}|$ reached at $|C_{WW}|=3$. A dash denotes a crossing outside the plotted range, and $\le 0.050$ indicates sensitivity at the lower edge of the scan. Flipping the relative sign to $\epsilon=-1$ changes these $95\%$ $\mathrm{CL}_s$ intercepts by at most $1.1\%$.}
\label{tab:intercepts}
\footnotesize
\begin{tabular}{ccccccc}
\toprule
$m_a$ & \multicolumn{3}{c}{Benchmark~A ($\pt^\gamma > 120\GeV$)} & \multicolumn{3}{c}{Benchmark~B Scouting ($\pt^\gamma > 50\GeV$)} \\
\cmidrule(lr){2-4}\cmidrule(lr){5-7}
(GeV) & $|C_{GG}|_{C_{WW}=0}$ & $|C_{WW}|_{|C_{GG}|=0.05}$ & $|C_{GG}|_{|C_{WW}|=3}$ & $|C_{GG}|_{C_{WW}=0}$ & $|C_{WW}|_{|C_{GG}|=0.05}$ & $|C_{GG}|_{|C_{WW}|=3}$ \\
 & ($95\%\,/\,5\sigma$) & ($95\%\,/\,5\sigma$) & ($95\%\,/\,5\sigma$) & ($95\%\,/\,5\sigma$) & ($95\%\,/\,5\sigma$) & ($95\%\,/\,5\sigma$) \\
\midrule
$15$  & $0.792\,/\,1.265$ & $1.924\,/\,\text{---}$ & $\le 0.050\,/\,0.321$ & $0.748\,/\,1.195$ & $1.205\,/\,1.927$ & $\le 0.050\,/\,\le 0.050$ \\
$25$  & $0.755\,/\,1.206$ & $1.967\,/\,\text{---}$ & $\le 0.050\,/\,0.402$ & $0.624\,/\,0.997$ & $1.230\,/\,1.966$ & $\le 0.050\,/\,\le 0.050$ \\
$40$  & $0.654\,/\,1.045$ & $1.881\,/\,\text{---}$ & $\le 0.050\,/\,0.102$ & $0.551\,/\,0.880$ & $1.676\,/\,2.682$ & $\le 0.050\,/\,\le 0.050$ \\
$50$  & $0.639\,/\,1.020$ & $1.952\,/\,\text{---}$ & $\le 0.050\,/\,0.298$ & $0.490\,/\,0.783$ & $1.933\,/\,\text{---}$ & $\le 0.050\,/\,0.216$ \\
$65$  & $0.582\,/\,0.929$ & $2.027\,/\,\text{---}$ & $\le 0.050\,/\,0.362$ & $0.487\,/\,0.778$ & $2.164\,/\,\text{---}$ & $\le 0.050\,/\,0.394$ \\
$75$  & $0.591\,/\,0.945$ & $2.022\,/\,\text{---}$ & $\le 0.050\,/\,0.360$ & $0.480\,/\,0.766$ & $2.210\,/\,\text{---}$ & $\le 0.050\,/\,0.409$ \\
$100$ & $0.556\,/\,0.889$ & $2.906\,/\,\text{---}$ & $\le 0.050\,/\,0.293$ & $0.438\,/\,0.699$ & $\text{---}\,/\,\text{---}$ & $0.053\,/\,0.306$ \\
$125$ & $0.563\,/\,0.899$ & $\text{---}\,/\,\text{---}$ & $0.221\,/\,0.537$ & $0.396\,/\,0.632$ & $\text{---}\,/\,\text{---}$ & $0.193\,/\,0.400$ \\
$150$ & $0.547\,/\,0.874$ & $\text{---}\,/\,\text{---}$ & $0.333\,/\,0.651$ & $0.390\,/\,0.624$ & $\text{---}\,/\,\text{---}$ & $0.300\,/\,0.527$ \\
\bottomrule
\end{tabular}
\end{table*}

Figs.~\ref{fig:contoursA} and~\ref{fig:contoursB} show how the sensitivity contours evolve as the $Z$ boson switches from a parent particle to a possible ALP decay product.
Table~\ref{tab:intercepts} lists the corresponding intersections along three reference slices.

\paragraph{Low-mass regime at $15$--$40\GeV$.}
At small $|C_{GG}|$, the nearly horizontal segments of the contours reflect $\BR(a\to gg)\simeq 1$ and the $C_{WW}^2$ scaling of $Z\to a\gamma$.
With $|C_{GG}|=0.05$, moving from A to B lowers the statistics-only $95\%$ $\mathrm{CL}_s$ intercept in $|C_{WW}|$ from $1.92$ to $1.21$ at $15\GeV$, from $1.97$ to $1.23$ at $25\GeV$, and from $1.88$ to $1.68$ at $40\GeV$.
The local $5\sigma$ thresholds in B are $1.93$, $1.97$, and $2.68$, respectively.
All of these electroweak intercepts exceed the corresponding equal-efficiency LEP limits (Table~\ref{tab:lep}), so any $5\sigma$ excess compatible with LEP at $15$--$40\GeV$ must receive a dominant gluon-induced contribution.

\paragraph{Endpoint transition at $50$--$75\GeV$.}
Two kinematic effects rapidly suppress on-shell $Z\to a\gamma$ decays.
From $50$ to $75\GeV$, the phase-space factor $(1-m_a^2/M_Z^2)^3$ falls from $0.342$ to $0.034$, while $E_\gamma^*$ drops from $31.9$ to $14.8\GeV$.
The minimum recoil imposed by the $50\GeV$ photon cut in Eq.~\eqref{eq:photon_recoil} consequently rises from $42.4$ to $141\GeV$.
At $50\GeV$, Benchmarks~A and~B give nearly identical statistics-only $|C_{WW}|$ limits ($1.95$ vs.\ $1.93$).
At $65$ and $75\GeV$, Benchmark~A outperforms Benchmark~B along $|C_{GG}|=0.05$ ($2.03$ and $2.02$ vs.\ $2.16$ and $2.21$), whereas Benchmark~B remains tighter along $C_{WW}=0$ ($0.487$ and $0.480$ vs.\ $0.582$ and $0.591$).
The same phase-space suppression weakens the LEP bounds as $(1-m_a^2/M_Z^2)^{-3/2}$, pushing the OPAL limit from $1.18$ at $50\GeV$ to $2.58$ at $65\GeV$ and $3.73$ at $75\GeV$, where off-shell $Z^*$ exchange and quark-radiated photons keep the HL-LHC accessible.

\paragraph{Above the $Z$ pole ($100$--$150\GeV$) and digluon saturation.}
Above $M_Z$, electroweak production proceeds through an off-shell $Z^*$, while direct gluon-induced production remains active at $C_{WW}=0$.
Along the pure-gluon axis, Benchmark~B reaches statistics-only $95\%$ $\mathrm{CL}_s$ limits of $|C_{GG}|=0.438$, $0.396$, and $0.390$ (local $5\sigma$ thresholds of $0.699$, $0.632$, and $0.624$) at $100$, $125$, and $150\GeV$, improving on Benchmark~A ($0.556$, $0.563$, and $0.547$) across all three masses.
Over $96.8\%$ of the gluon-induced exclusion statistic at $125$ and $150\GeV$ comes from the boosted topology.

The opening of the contours at small $|C_{GG}|$ above $M_Z$ follows directly from Eq.~\eqref{eq:signed_signal} and the decay competition in Fig.~\ref{fig:br_agg}.
At fixed $C_{GG}$, taking $r_C=|C_{WW}/C_{GG}|\to\infty$ gives
\begin{equation}
  S_i = C_{GG}^2\,\frac{G_i + r_C^2 W_i + \epsilon r_C I_i}{1 + \kappa(m_a) r_C^2}
  \xrightarrow[\textstyle r_C\to\infty]{} C_{GG}^2\,\frac{W_i}{\kappa(m_a)}.
  \label{eq:saturation}
\end{equation}
Once $\kappa r_C^2 \gg 1$, the $1/C_{WW}^2$ drop in $\BR(a\to gg)$ cancels the growth of electroweak production, so the digluon yield saturates at a rate proportional to $C_{GG}^2$.
At $|C_{WW}|=3$, the minimum $|C_{GG}|$ reached by Benchmark~B at $95\%$ $\mathrm{CL}_s$ rises from $0.053$ at $100\GeV$ to $0.193$ at $125\GeV$ and $0.300$ at $150\GeV$.
The coupling region where the digluon search saturates is precisely where $\BR(a\to Z\gamma)$ approaches unity.

\paragraph{Leading-order scale dependence of the coupling intercepts.}
The LO scale variations of $-12.8\%$ to $+16.6\%$ in Table~\ref{tab:pdf_scale} translate into $\sim 8\%$ shifts where the signal rate scales quadratically with a coupling, and into larger shifts near the $Z\gamma$ threshold where $\BR(a\to gg)$ varies rapidly with $r_C$.
At $100\GeV$ and $|C_{GG}|=0.05$ in Benchmark~A, for example, scaling both production modes up by $16.6\%$ moves the $95\%$ $\mathrm{CL}_s$ intercept from $|C_{WW}|=2.91$ to $2.50$, whereas scaling them down by $12.8\%$ pushes it beyond $|C_{WW}|=3$.

\section{Interplay of gluonic and electroweak couplings}\label{sec:discussion}

\subsection{Complementarity with LEP and search strategies across \texorpdfstring{$M_Z$}{MZ}}\label{sec:precision}

\begin{table}[!ht]
\centering
\caption{Upper limits on $|C_{WW}|$ at $95\%$ CL for $|C_{GG}|=0.05$ and $f_a=10\TeV$. A and B give expected statistics-only $\mathrm{CL}_s$ limits ($\epsilon=+1$). The last two columns use separate readings of OPAL Fig.~2(d) and ALEPH Fig.~16~\cite{OPAL:1996,ALEPH:1998} in Eq.~\eqref{eq:lep_transfer} with $R_{\mathrm{acc}}=1$. The OPAL curve starts at $20\GeV$.}
\label{tab:lep}
\small
\begin{tabular*}{\columnwidth}{@{\extracolsep{\fill}}crrrr@{}}
\toprule
$m_a$ & \multicolumn{2}{c}{HL-LHC ($\delta_b=0$)} & \multicolumn{2}{c}{LEP ($R_{\mathrm{acc}}=1$)} \\
\cmidrule(lr){2-3}\cmidrule(lr){4-5}
(GeV) & A & B & OPAL & ALEPH \\
\midrule
15 & 1.924 & 1.205 & --- & 0.55 \\
25 & 1.967 & 1.230 & 0.63 & 0.78 \\
40 & 1.881 & 1.676 & 0.71 & 1.15 \\
50 & 1.952 & 1.933 & 1.18 & 1.54 \\
65 & 2.027 & 2.164 & 2.58 & 2.93 \\
75 & 2.022 & 2.210 & 3.73 & 6.89 \\
\bottomrule
\end{tabular*}
\end{table}

Table~\ref{tab:lep} and the contours in Figs.~\ref{fig:contoursA} and~\ref{fig:contoursB} organize the parameter space into three physical regimes, each calling for a distinct experimental selection strategy.

\paragraph{Low-mass regime below $M_Z$ ($15$--$50\GeV$).}
For $|C_{GG}|=0.05$, the equal-efficiency LEP limits from OPAL and ALEPH ($|C_{WW}|<0.55$--$1.54$) are tighter than either HL-LHC selection at every mass from $15$ to $50\GeV$, even before accounting for systematic uncertainties.
The complementarity instead lies in the orthogonal orientation of the contours.
Because $\BR(a\to gg)\simeq 1$ already saturates the ALP decay probability below $M_Z$, radiative $Z$ decays at LEP yield nearly horizontal bounds insensitive to $|C_{GG}|$.
At the HL-LHC, quark-line photon radiation enables direct sensitivity to $C_{GG}$ even at $C_{WW}=0$, bending the contours vertically down to $|C_{GG}|=0.49$--$0.75$ in Benchmark~B ($0.64$--$0.79$ in Benchmark~A) for $\delta_b=0$.

Regarding selection strategy, lowering the photon threshold from $120$ to $50\GeV$ should not be viewed as a universal improvement at low mass.
While Benchmark~B increases the fiducial $aZ\gamma$ rate by factors of $5.0$--$11.1$ and sharpens statistics-only reach, the lower thresholds also admit a much steeper QCD and $\gamma+\mathrm{jets}$ continuum.
Once an independent per-bin error of $\delta_b=1\%$ is included, the expected gluon-induced limits at $15$--$50\GeV$ deteriorate to $|C_{GG}|=3.10$--$8.79$ in B and $3.15$--$5.76$ in A, and all $|C_{WW}|$ limits move above $3$.
In this regime, low-threshold scouting is therefore effective only if accompanied by stringent continuum shape control and purity enhancement (such as the mass-decorrelated multivariate working points of Sec.~\ref{sec:mva}), and its primary role is to retain trigger acceptance for gluon-induced production and preserve the $m(a,\gamma)$ shape information discussed in Sec.~\ref{sec:origin}.

\paragraph{Endpoint transition regime ($65$--$75\GeV$).}
Near the $Z\to a\gamma$ kinematic endpoint, the relative standing of LEP and HL-LHC reverses.
At $65$ and $75\GeV$, the statistics-only HL-LHC limits in Benchmark~A ($|C_{WW}|_{95}=2.03$ and $2.02$) are stronger than both OPAL ($2.58$ and $3.73$) and ALEPH ($2.93$ and $6.89$), although retaining this edge still requires sub-percent local control of the continuum (at $\delta_b=0.1\%$, Benchmark~A yields $|C_{WW}|_{95}=2.96$ and $2.75$, while Benchmark~B exceeds $3$).
Crucially, the optimal HL-LHC trigger strategy splits by interaction at the same ALP mass.
For electroweak-dominated signals, the harder photon and jet thresholds of Benchmark~A outperform Benchmark~B because the shrinking decay-photon energy $E_\gamma^*$ forces signal events onto high recoil anyway, so tighter cuts reject continuum faster than signal.
For gluon-induced signals, Benchmark~B retains tighter $|C_{GG}|$ reach ($0.49$ and $0.48$ vs.\ $0.58$ and $0.59$ at $\delta_b=0$).

\paragraph{Above the $Z$ pole ($100$--$150\GeV$).}
Above $M_Z$, on-shell radiative $Z$ decays are closed and the continuum background falls rapidly.
This mass window is the least sensitive to background systematic uncertainties in the photon-tagged digluon search.
Even with an independent per-bin uncertainty of $\delta_b=1\%$, both selections reach $|C_{GG}|<2$ across $100$--$150\GeV$, giving $|C_{GG}|_{95}=1.65$, $1.30$, and $1.03$ in Benchmark~A and $1.47$, $0.96$, and $0.76$ in Benchmark~B.
Lowering the threshold with boosted-jet scouting therefore tightens the systematics-included gluon coupling limits by about a quarter at $125$ and $150\GeV$ while keeping the expected limits below $|C_{GG}|=1$.
At large coupling ratios $|C_{WW}/C_{GG}|\gtrsim 1/\sqrt{\kappa(m_a)}$, where Eq.~\eqref{eq:saturation} suppresses the digluon channel, the optimal experimental strategy switches from $a\to gg$ to direct $a\to Z\gamma$ resonance searches~\cite{Ding:2024lum}.

\subsection{Testing the production origin of a resonance below \texorpdfstring{$M_Z$}{MZ}}\label{sec:origin}

\begin{figure*}[tbp]
\centering
\includegraphics[width=0.96\textwidth]{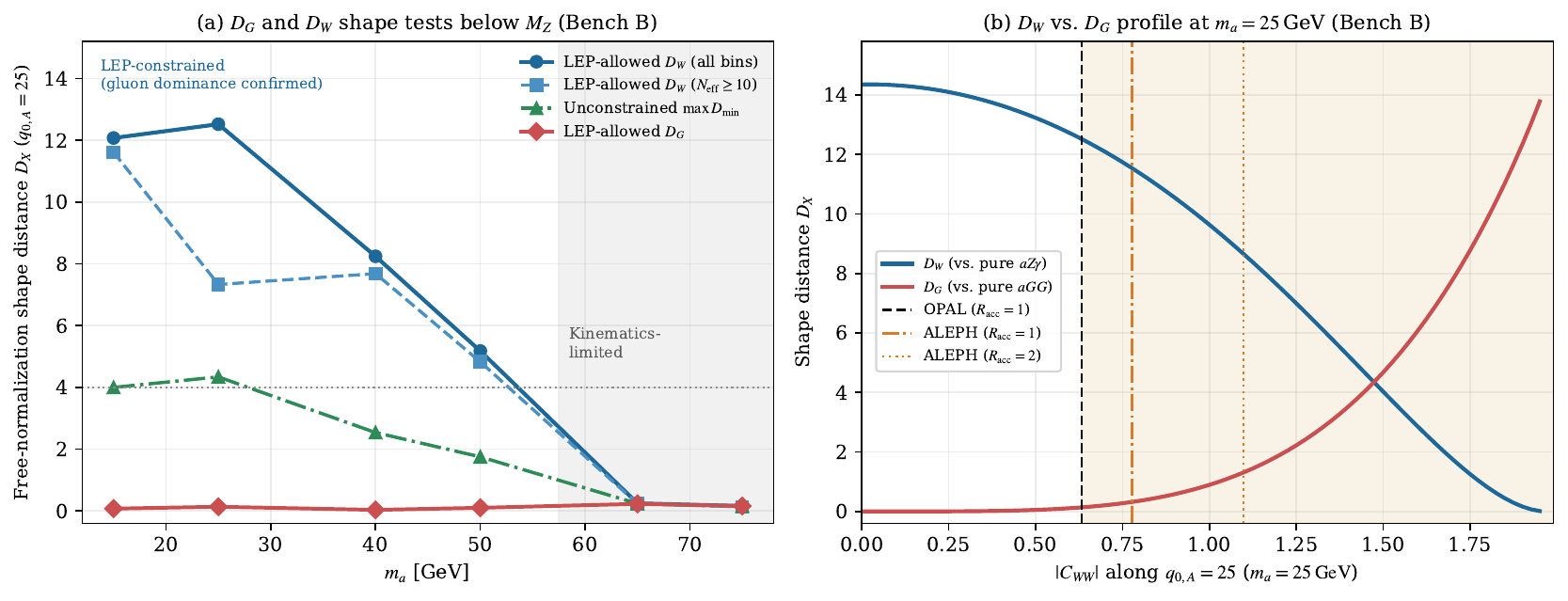}
\caption{The $D_G$ and $D_W$ shape tests in Benchmark~B at fixed local $5\sigma$ discovery significance ($q_{0,A}=25$, $\epsilon=+1$, fixed background). (a) Unconstrained maximum of $D_{\min}=\min(D_G,D_W)$ compared with the individual distances $D_W$ (all retained bins and $\neff\ge 10$ subset) and $D_G$ evaluated at the optimal mixture allowed by the tighter LEP limit ($R_{\mathrm{acc}}=1$, using ALEPH at $15\GeV$ and OPAL at $25$--$75\GeV$). The horizontal dotted line marks $D_X=4$. (b) Profile of $D_W$ and $D_G$ as a function of $|C_{WW}|$ along the $q_{0,A}=25$ trajectory at $m_a=25\GeV$, showing the conditional OPAL and ALEPH bounds for $R_{\mathrm{acc}}=1$ and the sensitivity to $R_{\mathrm{acc}}=2$.}
\label{fig:origin}
\end{figure*}

\begin{table*}[tbp]
\centering
\caption{The $D_G$ and $D_W$ shape tests in Benchmark~B across $15$--$75\GeV$ at fixed discovery distance $q_{0,A}=25$ ($\epsilon=+1$, fixed background). Here $\rho_{GW}$ is the background-weighted cosine between the $G$ and $W$ templates, and $\max D_{\min}$ is the unconstrained optimum before LEP bounds. The remaining columns evaluate the most distinguishable mixture permitted by the tighter conditional LEP bound ($R_{\mathrm{acc}}=1$, ALEPH at $15\GeV$ and OPAL at $25$--$75\GeV$), listing the optimal couplings $(|C_{GG}|,|C_{WW}|)$, shape distances $D_G$ and $D_W$ on all retained bins, $D_W$ after omitting sparse continuum bins with $\neff<10$, and the fractional shift $\Delta|C_{GG}|/|C_{GG}|$ obtained when fitting that mixture with a pure-gluon template. Values in parentheses give the corresponding ALEPH ($R_{\mathrm{acc}}=1$) results at $25$--$50\GeV$.}
\label{tab:origin}
\small
\begin{tabular*}{\textwidth}{@{\extracolsep{\fill}}crcccccc@{}}
\toprule
$m_a$ & $\rho_{GW}$ & Unconstrained & LEP-allowed & $D_G$ & $D_W$ & $D_W$ & Gluon-only fit bias \\
(GeV) & & $\max D_{\min}$ & $(|C_{GG}|,|C_{WW}|)$ & (vs.\ pure $G$) & (vs.\ pure $W$) & ($\neff\ge 10$) & $\Delta|C_{GG}|/|C_{GG}|$ \\
\midrule
15 & 0.680 & 4.00 & $(1.16, 0.54)$ & 0.08 & 12.08 & 11.62 & $+2.5\%$ \\
25 & 0.652 & 4.34 & $(0.96, 0.63)$ & 0.14 (0.32) & 12.52 (11.55) & 7.33 (6.84) & $+3.3\%$ ($+5.2\%$) \\
40 & 0.797 & 2.54 & $(0.85, 0.71)$ & 0.04 (0.27) & 8.25 (6.72) & 7.69 (6.29) & $+2.9\%$ ($+8.3\%$) \\
50 & 0.860 & 1.75 & $(0.73, 1.18)$ & 0.10 (0.32) & 5.18 (4.21) & 4.83 (3.93) & $+7.0\%$ ($+13.0\%$) \\
65 & 0.981 & 0.24 & $(0.52, 2.58)$ & 0.23 & 0.25 & 0.24 & $+48.4\%$ \\
75 & 0.988 & 0.16 & $(0.52, 2.62)$ & 0.16 & 0.16 & 0.14 & $+47.9\%$ \\
\bottomrule
\end{tabular*}
\end{table*}

If a low-mass hadronic resonance accompanied by a photon is observed at the HL-LHC, an immediate question arises.
Can the event kinematics across the $Z$ and continuum categories identify which interaction produced the peak, or separate a two-operator mixture from a single-operator explanation?
To separate discovery sensitivity from origin sensitivity cleanly, we evaluate the expected counts $n_i=B_i+S_i$ in Benchmark~B at fixed background and fit them with each freely normalized pure production template $X\in\{G,W\}$,
\begin{equation}
  D_X = \min_{\mu\ge 0}\,2\sum_i\left[\mu X_i - S_i + n_i\ln\frac{n_i}{B_i + \mu X_i}\right].
  \label{eq:shape_test}
\end{equation}
Here $D_G$ measures how strongly the observed spectrum disfavors a pure gluon-induced origin, while $D_W$ measures how strongly it disfavors a pure electroweak ($Z\to a\gamma$) origin, with no external prior placed on the fitted normalization $\mu$.
We scan same-sign mixtures ($0.05\le |C_{GG}|\le 2$, $0\le |C_{WW}|\le 3$) and rescale the overall coupling strength along each ratio so that the background-only deviance is fixed to $q_{0,A}=25$ (nominal local $5\sigma$ discovery).
In the small-signal limit without interference, the background-weighted cosine $\rho_{GW}=(G,W)_B/(\|G\|_B\|W\|_B)$, with $(X,Y)_B=\sum_i X_i Y_i/B_i$, bounds the harder of the two pure-shape tests by $\max D_{\min}\equiv\max\min(D_G,D_W)\simeq q_{0,A}(1-\rho_{GW})/2$.

Table~\ref{tab:origin} and Fig.~\ref{fig:origin} summarize the resulting shape distances $D_G$ and $D_W$ across $15$--$75\GeV$, showing what HL-LHC kinematics can establish once the LEP bounds are imposed.

\paragraph{Confirming gluon dominance and breaking coupling degeneracy at $15$--$50\GeV$.}
Before applying LEP limits, the $Z$-mass categorization reduces $\rho_{GW}$ substantially at low mass (from $0.848$ to $0.652$ at $25\GeV$), allowing an unconstrained maximum $D_{\min}=4.00$ at $15\GeV$, $4.34$ at $25\GeV$, $2.54$ at $40\GeV$, and $1.75$ at $50\GeV$.
Imposing the LEP bounds ($R_{\mathrm{acc}}=1$) restricts the electroweak coupling to $|C_{WW}|\le 0.55$--$1.54$, pushing the allowed $5\sigma$ signal into the gluon-dominated region (left of the vertical bounds in Fig.~\ref{fig:origin}(b)).
Examining $D_G$ and $D_W$ separately reveals two complementary outcomes.
First, $D_W$ remains large across $15$--$50\GeV$, reaching $12.08$ ($15\GeV$), $12.52$ ($25\GeV$), $8.25$ ($40\GeV$), and $5.18$ ($50\GeV$) at the tighter LEP boundary (and $11.55$, $6.72$, and $4.21$ under ALEPH at $25$, $40$, and $50\GeV$).
Because low-statistics simulation bins can inflate shape weights, we repeat the test after removing every bin with raw continuum effective count $\neff=(\sum u_e)^2/\sum u_e^2 < 10$ and rescaling back to $q_{0,A}=25$.
Even on this better-supported subset, $D_W$ stays at $11.62$, $7.33$, $7.69$, and $4.83$ across $15$--$50\GeV$ (Fig.~\ref{fig:origin}(a)).
The photon-tagged categories can therefore positively falsify a pure $Z\to a\gamma$ origin from HL-LHC kinematics alone, providing an independent collider check of gluon dominance (and exposing any discrepancy with the $R_{\mathrm{acc}}=1$ LEP transfer if an observed peak were instead concentrated in the $Z$ window).

Second, the smallness of $D_G$ ($0.04$--$0.14$ under the tighter LEP bound, $0.27$--$0.32$ under ALEPH) has an equally direct operational implication.
In an unconstrained two-operator EFT, a single resonance peak suffers from a flat direction between $C_{GG}$ and $C_{WW}$.
Combining LEP's horizontal bound on $|C_{WW}|$ with an HL-LHC $5\sigma$ observation breaks that degeneracy.
Fitting the maximum LEP-allowed mixture with a single pure-gluon template overestimates $|C_{GG}|$ by only $2.5\%$ to $7.0\%$ across $15$--$50\GeV$ under the tighter LEP limit ($2.5\%$ to $13.0\%$ under ALEPH, last column of Table~\ref{tab:origin}).
Thus, at $15$--$50\GeV$ the HL-LHC delivers a clean measurement of $|C_{GG}|$ with bounded electroweak contamination, while resolving a subdominant $C_{WW}$ contribution ($D_G<1$) is naturally assigned to lepton-collider $Z$ factories.

\paragraph{Two distinct degeneracy mechanisms across $M_Z$.}
Comparing $15$--$50\GeV$ with $65$--$75\GeV$ in Fig.~\ref{fig:origin}(a) and Table~\ref{tab:origin} separates two physically different causes of limited discrimination.
At $15$--$50\GeV$, the two production templates are kinematically distinct ($\rho_{GW}=0.65$--$0.86$); it is precisely this shape separation combined with LEP's suppression of $|C_{WW}|$ that yields both strong rejection of pure $Z\to a\gamma$ ($D_W\gg 1$) and an externally limited sensitivity to a small subdominant $C_{WW}$ admixture ($D_G<1$).
At $65$ and $75\GeV$, LEP weakens so strongly that it barely restricts the optimal mixture, yet $D_G$ and $D_W$ both collapse to $0.16$--$0.25$.
Here the limitation is kinematic because the on-shell $Z\to a\gamma$ phase space shrinks sharply and the photon threshold suppresses the on-shell $Z$ pole, leaving selected electroweak events dominated by high-recoil and off-shell $Z^*$ production whose recoil spectra mimic gluon-induced production ($\rho_{GW}=0.981$--$0.988$), so a pure-gluon fit to an allowed mixture can shift $|C_{GG}|$ by nearly $50\%$.
Separating $C_{GG}$ from $C_{WW}$ near the endpoint therefore requires combining $pp\to a\gamma j$ with an orthogonal channel such as $pp\to aj$ or multiboson measurements.
Across all masses, reversing the relative sign $\epsilon$ shifts rates slightly but leaves almost no residual shape once both couplings are refitted ($D_{\mathrm{opp}}\lesssim 0.02$ at the bisector mixtures of $25$ and $50\GeV$).

\paragraph{How additional information can sharpen the diagnosis.}
Two concrete developments could improve this shape-discrimination reach beyond our baseline binary $Z$ tag.
First, our event-level nested-partition check on the raw pooled background within the $30\%$ peak (requiring $\neff\ge 10$ per merged cell) shows that subdividing the non-$Z$ continuum into $m(a_{\mathrm{cand}},\gamma)<200\GeV$, $200$--$400\GeV$, and $>400\GeV$ raises the $25\GeV$ unconstrained geometric optimum from $1.13$ (binary $Z$ tag alone) to $2.87$.
Measuring a joint differential $(m_{\mathrm{cand}}, m(a_{\mathrm{cand}},\gamma))$ spectrum rather than a single $Z$-mass window therefore recovers substantial off-pole shape information.
Second, the LEP boundaries in Fig.~\ref{fig:origin}(b) scale as $\sqrt{R_{\mathrm{acc}}}$.
If broader gluon-jet fragmentation lowers the LEP efficiency relative to quark jets such that $R_{\mathrm{acc}}=2$, the ALEPH-allowed $D_{\min}$ rises to $1.31$ ($1.48$ for $\epsilon=-1$) at $25\GeV$ and $1.42$ ($1.75$ for $\epsilon=-1$) at $50\GeV$.
A dedicated LEP efficiency transfer for $a\to gg$ would remove the largest external ambiguity in the coupling plane below $M_Z$.

\section{Conclusions and outlook}\label{sec:conclusions}

We studied the sensitivity of the HL-LHC ($14\TeV$, $3\abinv$) to independent gluonic ($C_{GG}$) and electroweak ($C_{WW}$) couplings of a photophobic ALP in $pp\to a\gamma j$ with $a\to gg$ across $m_a=15$--$150\GeV$ at $f_a=10\TeV$.
We combined boosted and resolved hadronic mass spectra across the four-quadrant $(C_{GG}, C_{WW})$ plane while retaining $aGG$--$aZ\gamma$ interference.

Our results tie the defining property of a photophobic ALP directly to the collider motivation for an associated-photon search.
Suppressing the tree-level $a\gamma\gamma$ vertex silences diphoton resonances without rendering single-photon final states insensitive.
Electroweak gauge invariance protects the $aZ\gamma$ vertex whenever $C_{WW}\neq 0$, while initial-state quark radiation supplies an accompanying photon even at $C_{WW}=0$.
Because $pp\to a\gamma j$ ($a\to gg$) exploits both mechanisms simultaneously, it acts as a dual probe across $M_Z$ and divides the mass spectrum into three physical regimes with distinct search strategies.

\begin{enumerate}
  \item \textit{Low-mass regime below $M_Z$ ($15$--$50\GeV$).}
  Since $\BR(a\to gg)\simeq 1$ saturates below $M_Z$, radiative $Z$ decays at LEP tightly bound $|C_{WW}|$ independently of $C_{GG}$, whereas direct HL-LHC production provides an orthogonal probe of $|C_{GG}|$.
  Lowering the photon threshold boosts low-mass fiducial rates and statistics-only reach, but the steep continuum makes low-mass scouting highly vulnerable to local shape systematics ($\delta_b$).
  Scouting in this window therefore requires stringent continuum control and purity tagging, serving primarily to preserve low-mass trigger acceptance and $m(a,\gamma)$ kinematic sensitivity rather than to compete with LEP along $C_{WW}$.
  For a LEP-compatible $5\sigma$ resonance, the $D_G$ and $D_W$ shape tests strongly disfavor a pure $Z\to a\gamma$ origin from HL-LHC kinematics alone, confirming gluon dominance and keeping the pure-gluon $|C_{GG}|$ extraction bias at the few-percent level under the tighter LEP bound, while resolving a subdominant $C_{WW}$ component ($D_G\le 0.32$) remains the domain of lepton-collider $Z$ measurements or differential off-pole $m(a,\gamma)$ spectra.
  \item \textit{Endpoint transition ($65$--$75\GeV$).}
  Phase-space suppression of $Z\to a\gamma$ rapidly relaxes LEP constraints, allowing HL-LHC statistics-only electroweak sensitivity to overtake LEP provided sub-percent continuum control is achieved.
  Here the optimal trigger strategy splits by interaction at the same mass.
  Conventional high-threshold readout (Benchmark~A) performs better for electroweak-dominated signals whose shrinking decay-photon energy forces events onto high recoil, whereas data scouting (Benchmark~B) remains superior along the gluonic axis.
  Because off-shell $Z^*$ and gluon-induced recoil spectra converge ($\rho_{GW}\ge 0.98$), kinematic shape tests lose discriminating power and breaking the coupling degeneracy requires orthogonal channels.
  \item \textit{Above the $Z$ pole ($100$--$150\GeV$).}
  Once on-shell $a\to Z\gamma$ opens, decay competition saturates the digluon yield at large $|C_{WW}/C_{GG}|$, indicating where experimental searches should transition to direct $a\to Z\gamma$ decays.
  Along the gluonic direction, rapidly falling continuum backgrounds make boosted-jet scouting (Benchmark~B) the mass window least sensitive to background systematic uncertainties across the entire scan, retaining expected $95\%$ $\mathrm{CL}_s$ sensitivity below $|C_{GG}|=1$ at $125$ and $150\GeV$ even with independent $1\%$ per-bin uncertainties.
\end{enumerate}

Looking ahead, experimental low-mass searches will benefit most from data-driven sideband modeling of the continuum, jet-mass calibration on the reconstructed $W\gamma$ and $Z\gamma$ peaks~\cite{ATLAS:2025pgam,CMS:EXO24027,CMS:EXO24007}, control-region validation of mass-decorrelated taggers (Sec.~\ref{sec:mva}), and joint boosted and resolved $(m_{\mathrm{cand}}, m(a_{\mathrm{cand}},\gamma))$ differential spectra.
On the theoretical side, separate higher-order QCD and electroweak predictions for $aGG$ and $aZ\gamma$ production, together with a dedicated LEP $q\bar q$-to-$gg$ efficiency transfer, would place future combinations on a firm quantitative footing.
Taken together, photon-tagged hadronic resonance searches provide a mass-resolved probe of gluon-induced photophobic ALPs on both sides of $M_Z$ while clarifying where hadron-collider kinematics, lepton-collider $Z$ decays, and electroweak $Z\gamma$ searches each play the decisive role.

\begin{acknowledgments}
This work was supported in part by the National Natural Science Foundation of China (NNSFC) under Grants No.~12675136, No.~12335005, and No.~12575118.
\end{acknowledgments}

\section*{Data Availability}
The HL-LHC \textsc{Delphes} detector card, \texttt{ALP\_int} UFO configuration, event-generation drivers, Monte Carlo metadata, event-level template tables, binned $\mathrm{CL}_s$ grids, and shape-test datasets generated in this study are archived by the authors and are available from the corresponding author upon reasonable request.

\appendix
\section{Decay properties and uncertainties}\label{app:checks}

\subsection{Decay width and lifetime}\label{app:width}

\begin{table*}[tbp]
\centering
\caption{ALP decay properties for $f_a=10\TeV$ and $s_W^2=0.2336991$ from Eqs.~\eqref{eq:gam_gg}--\eqref{eq:br_agg}. The two entries in the width-to-mass ratio and branching fraction columns correspond to $C_{WW}=1.65$ and $3.0$, respectively. The proper decay length is quoted for $C_{WW}=1.65$.}
\label{tab:widths}
\resizebox{\textwidth}{!}{\begin{tabular}{cccccc}
\toprule
$m_a$ (GeV) & $|C_{GG}|$ & $\Gamma(a\to gg)$ (GeV) & $\Gamma_{\mathrm{tot}}/m_a$ ($C_{WW}=1.65\,/\,3.0$) & $c\tau_a$ (mm) & $\BR(a\to gg)$ ($C_{WW}=1.65\,/\,3.0$) \\
\midrule
$15$  & $0.05$ & $5.37\times 10^{-8}$ & $3.58\times 10^{-9}\,/\,3.58\times 10^{-9}$ & $3.67\times 10^{-6}$ & $1.000\,/\,1.000$ \\
$15$  & $2.00$ & $8.59\times 10^{-5}$ & $5.73\times 10^{-6}\,/\,5.73\times 10^{-6}$ & $2.30\times 10^{-9}$ & $1.000\,/\,1.000$ \\
$25$  & $0.05$ & $2.49\times 10^{-7}$ & $9.95\times 10^{-9}\,/\,9.95\times 10^{-9}$ & $7.93\times 10^{-7}$ & $1.000\,/\,1.000$ \\
$50$  & $0.05$ & $1.99\times 10^{-6}$ & $3.98\times 10^{-8}\,/\,3.98\times 10^{-8}$ & $9.92\times 10^{-8}$ & $1.000\,/\,1.000$ \\
$75$  & $0.05$ & $6.71\times 10^{-6}$ & $8.95\times 10^{-8}\,/\,8.95\times 10^{-8}$ & $2.94\times 10^{-8}$ & $1.000\,/\,1.000$ \\
$100$ & $0.05$ & $1.59\times 10^{-5}$ & $2.22\times 10^{-7}\,/\,3.68\times 10^{-7}$ & $8.87\times 10^{-9}$ & $0.716\,/\,0.432$ \\
$100$ & $0.20$ & $2.55\times 10^{-4}$ & $2.61\times 10^{-6}\,/\,2.76\times 10^{-6}$ & $7.56\times 10^{-10}$ & $0.976\,/\,0.924$ \\
$125$ & $0.05$ & $3.11\times 10^{-5}$ & $2.36\times 10^{-6}\,/\,7.24\times 10^{-6}$ & $6.68\times 10^{-10}$ & $0.105\,/\,0.034$ \\
$125$ & $0.20$ & $4.97\times 10^{-4}$ & $6.09\times 10^{-6}\,/\,1.10\times 10^{-5}$ & $2.59\times 10^{-10}$ & $0.653\,/\,0.363$ \\
$125$ & $2.00$ & $4.97\times 10^{-2}$ & $4.00\times 10^{-4}\,/\,4.05\times 10^{-4}$ & $3.95\times 10^{-12}$ & $0.995\,/\,0.983$ \\
$150$ & $0.05$ & $5.37\times 10^{-5}$ & $7.81\times 10^{-6}\,/\,2.50\times 10^{-5}$ & $1.68\times 10^{-10}$ & $0.046\,/\,0.014$ \\
$150$ & $0.20$ & $8.59\times 10^{-4}$ & $1.32\times 10^{-5}\,/\,3.04\times 10^{-5}$ & $9.98\times 10^{-11}$ & $0.435\,/\,0.189$ \\
$150$ & $2.00$ & $8.59\times 10^{-2}$ & $5.80\times 10^{-4}\,/\,5.98\times 10^{-4}$ & $2.27\times 10^{-12}$ & $0.987\,/\,0.959$ \\
\bottomrule
\end{tabular}}
\end{table*}

Table~\ref{tab:widths} gives the partial width $\Gamma(a\to gg)$, the total width in units of $m_a$, the proper decay length $c\tau_a=\hbar c/\Gamma_{\mathrm{tot}}$, and the digluon branching fraction.
Over the scanned parameter range the largest width-to-mass ratio is $5.98\times 10^{-4}$, and the longest proper decay length is $3.67\times 10^{-6}\,\mathrm{mm}$.
The ALP therefore decays promptly and its intrinsic width is small compared with the $5\GeV$ mass bins used in the search.

\subsection{EFT validity and post-selection energy scales}\label{app:eft}

For $f_a = 10\TeV$ across our displayed coupling domain ($|C_{GG}| \le 2.0$, $|C_{WW}| \le 3.0$), the weak-coupling cutoff estimator $\Lambda_{\mathrm{est}} \equiv f_a/\max(|C_{GG}|,|C_{WW}|)$ has a minimum value of $3.33\TeV$, far above our mass range $m_a = 15$--$150\GeV$~\cite{Georgi:1992dw,Brivio:2017ije,Feng:2026wwjj}.
Inspecting the Les Houches event (LHE) records confirms that fewer than $0.8\%$ of signal events exceed $\sqrt{\hat{s}}=3.33\TeV$ across all benchmarks, and truncating events above $3.33\TeV$ shifts the Benchmark~B $|C_{GG}|_{95}$ crossings at $|C_{WW}|=3$ by less than $0.002$ at $125$ and $150\GeV$.

A much tighter illustrative proxy comes from the $2\to 2$ $VV\to Va$ partial-wave unitarity estimate at $J=1$, $\sqrt{\hat{s}}\lesssim 1\TeV\,(1.4/|C_{WW}|)^{1/3}$~\cite{Brivio:2021fog,Feng:2026wwjj}, which evaluates to $0.776\TeV$ at $|C_{WW}|=3.0$ (although this reaction differs from our $q\bar q/qg\to a\gamma j$ production process and is not a strict bound on it).
Because offline photon and boosted-jet cuts preferentially select harder events, the energy fraction must be inspected after event selection rather than at generation alone.
In Benchmark~B, the fraction of the $W$ component exceeding $\sqrt{\hat{s}}=0.776\TeV$ remains small in the selected peaks below $M_Z$ ($6.2\%$ at $25\GeV$ and $22.6\%$ at $50\GeV$, compared with $1.6\%$ and $6.3\%$ at generation).
At $125$ and $150\GeV$, however, the selected peak fraction rises to $85.6\%$ and $94.3\%$ (versus $33.3\%$ and $39.4\%$ at generation), and removing all events above $0.776\TeV$ shifts the $|C_{WW}|=3$ crossings in $|C_{GG}|$ from $0.193$ and $0.300$ to $0.807$ and $1.016$.
The extreme high-mass, large-$|C_{WW}|$ corners of Figs.~\ref{fig:contoursA} and~\ref{fig:contoursB} should therefore be interpreted as dimension-five EFT extrapolations sensitive to UV unitarization.

\subsection{Binned local shape systematics vs.\ global normalization}\label{app:syst}

Consider a multi-bin invariant-mass bump hunt with per-bin background yields $B_i$ and uncorrelated local shape or spurious-signal uncertainties $\sigma_{b,i} = \delta_b B_i$.
The Asimov discovery significance $\mathcal{S}(\delta_b)$ including these uncertainties is given by~\cite{Cowan:2010js,Cowan:2012note}
\begin{align}
  \mathcal{S}^2(\delta_b) = \sum_i 2\Bigg[
    &(S_i+B_i)\ln\frac{(S_i+B_i)(B_i+\sigma_{b,i}^2)}{B_i^2 + (S_i+B_i)\sigma_{b,i}^2} \nonumber\\
    &- \frac{B_i^2}{\sigma_{b,i}^2}\ln\left(1 + \frac{\sigma_{b,i}^2 S_i}{B_i(B_i+\sigma_{b,i}^2)}\right)
  \Bigg].
  \label{eq:asimov_syst}
\end{align}
In the small-signal limit ($S_i \ll B_i$), Eq.~\eqref{eq:asimov_syst} approaches $\mathcal{S}(\delta_b) \simeq [\sum_i S_i^2 / (B_i + \delta_b^2 B_i^2)]^{1/2}$.
A correlated global normalization nuisance is profiled down to the statistical precision of the sidebands ($\sim 1/\sqrt{\sum B_i}$), whereas an uncorrelated per-bin shape uncertainty cannot be profiled away by distant sidebands and produces the $\delta_b = 1\%$--$5\%$ scaling in Table~\ref{tab:cls} and Fig.~\ref{fig:cls}(b).

\subsection{Matrix-element reweighting and template stability}\label{app:bootstrap}

To construct the signed templates $(G_i, W_i, I_i)$ in Eq.~\eqref{eq:signed_signal} across all four quadrants of the $(C_{GG}, C_{WW})$ plane, we evaluate standalone \textsc{MadGraph5} spin- and color-averaged squared production matrix elements $F(u,v)=|\mathcal{M}(C_{GG}=u, C_{WW}=v)|^2$ over all 12 light-flavor partonic channels ($q\bar q\to a\gamma g$, $qg\to a\gamma q$, and their crossings) at the stored hard momenta and event value of $\alpha_s$ for each simulated event $e$ in the union of the $S_{GG}$ and $S_{WW}$ proposals, forming
\begin{align}
  K_G &= F(1,0), \qquad K_W = F(0,1), \nonumber\\
  K_I &= [F(1,1) - F(-1,1)]/2, \nonumber\\
  K_M &= 0.05^2 K_G + 3^2 K_W + 0.15 K_I.
  \label{eq:kernels}
\end{align}
With $N_G=N_M=5{,}000$ generated events per proposal and fiducial production cross sections $\sigma_G$ and $\sigma_M$ obtained by dividing out the generator digluon branching fractions, each reconstructed event entering bin $i$ contributes to the multiple-importance-sampling estimator~\cite{Veach:1995}
\begin{align}
  X_i &= \mathcal{L}\sum_{e\in i} \frac{K_X(e)}{N_G K_G(e)/\sigma_G + N_M K_M(e)/\sigma_M}, \nonumber\\
  X &\in \{G, W, I\}.
  \label{eq:mis}
\end{align}
Across all $180{,}000$ signal events, the algebraic identity $F(1,1)+F(-1,1)=2(K_G+K_W)$ holds to relative precision $10^{-15}$, and every bin satisfies $I_i^2\le 4 G_i W_i$.
Dedicated independent mixed simulations in Benchmark~B at $(m_a,C_{GG},C_{WW})=(25\GeV,\pm 0.5,1)$ and $(125\GeV,\pm 0.2,1)$ match Eq.~\eqref{eq:signed_signal} to within $0.17\%$ in parton-level cross sections and within $1.5$ combined sampling standard deviations in boosted peak efficiencies, using $10{,}000$-event validation samples per sign at $25\GeV$.

We test the stability of our projections against finite Monte Carlo statistics using 400 paired Poisson bootstrap replicas of the selected signal and simulated background events, assigning a common unit-mean Poisson weight whenever the same background event enters both benchmarks.
We hold the selections, $\tauDDT$ coefficients, and nominal bin masks fixed, refit the continuum in each replica, and require $B_i\ge 1$ in every retained bin.

At $\delta_b=0$, all 400 replicas yield valid crossings along $|C_{GG}|=0.05$, giving central $68\%$ intervals for the Benchmark~B to Benchmark~A ratio of $|C_{WW}|_{95}$ equal to $0.602$--$0.662$ at $25\GeV$ and $0.927$--$1.006$ at $50\GeV$.
The statistics-only gain of scouting is therefore stable at $25\GeV$, whereas the two selections have statistically indistinguishable electroweak reach at $50\GeV$.
At $\delta_b=0.1\%$, $395$ of $400$ Benchmark~B replicas cross within $|C_{WW}|\le 3$ at $25\GeV$ (central $68\%$ interval $1.81$--$2.33$), while only $60$ of $400$ cross at $50\GeV$ because sparsely populated sideband bins in the boosted $Z$ region can shift the interpolation range.

We also check the impact of low-support continuum bins ($\neff<10$) on the nominal limits.
Removing bins with $\neff<10$ moves the statistics-only Benchmark~B $|C_{WW}|_{95}$ limit from $1.230$ to $1.413$ at $25\GeV$ and from $1.933$ to $1.950$ at $50\GeV$.
Above $M_Z$, where $\delta_b=1\%$ gluon-induced limits in Benchmark~B are $0.960$ at $125\GeV$ and $0.763$ at $150\GeV$, excluding bins with $\neff<10$ shifts them to $1.128$ and $1.001$, respectively.
These shifts highlight the importance of high-statistics data-driven sideband modeling in an experimental analysis.


\end{document}